\documentclass[11pt,a4paper]{article}

\usepackage[utf8]{inputenc}
\usepackage[T1]{fontenc}
\usepackage{lmodern}
\usepackage[margin=1in]{geometry}
\usepackage{amsmath,amssymb,amsfonts,amsthm}
\usepackage{thmtools,thm-restate}
\usepackage{mathrsfs}
\usepackage{mathtools}
\usepackage{bm}
\usepackage{enumitem}
\usepackage[colorlinks=true,linkcolor=blue,citecolor=blue,urlcolor=blue]{hyperref}

\newtheorem{theorem}{Theorem}[section]
\newtheorem{proposition}[theorem]{Proposition}
\newtheorem{corollary}[theorem]{Corollary}
\newtheorem{lemma}[theorem]{Lemma}

\theoremstyle{definition}
\newtheorem{definition}[theorem]{Definition}
\newtheorem{notation}[theorem]{Notation}

\theoremstyle{remark}
\newtheorem{remark}[theorem]{Remark}

\newcommand{\Vhat}{\widehat{V}}

\newcommand{\nablahat}{\widehat{\nabla}}
\newcommand{\Ttilde}{\widetilde{T}}
\newcommand{\Xtilde}{\widetilde{X}}

\newcommand{\Ktilde}{\widetilde{K}}
\newcommand{\Hcal}{\mathcal{H}}
\newcommand{\Mfrak}{\mathfrak{M}}
\newcommand{\tr}{\operatorname{tr}}
\newcommand{\Ric}{\operatorname{Ric}}
\newcommand{\Rscal}{R_{\mathrm{scal}}}

\title{\textbf{A \textit{b}-Mass Function in Melrose's \textit{b}-Geometry: Gauge-Adapted Horizons, Trapped Surfaces, and a Variational Mass Bound}}

\author{
Jean Baptiste PATENOU\thanks{Email: \texttt{jeanbaptiste.patenou@univ-dschang.org}, \texttt{patenou@gmail.com}} \\
\small University of Dschang, Cameroon \\
\small Faculty of Science, Department of Mathematics and Computer Science \\
\small Research Unit of Mathematics and Applications (URMA)\\
\small Research Unit for Disease Modelling and Health Responses Assessment (URMERIS)\\
\small ORCID: https://orcid.org/0000-0003-3421-144X
}

\date{\today}

\begin{document}

\maketitle
\begin{abstract}
We develop a $b$-geometric framework on manifolds with corners to analyze causal horizons, trapped surface formation, and mass lower bounds in collapsing spacetimes up to future timelike infinity, positioned relative to the classical Cartan horizon criterion $g^{rr}_{\mathrm{st}} = 0$. Embedding a spacetime solved in a shifted ADM temporal gauge into a conformally compactified manifold with corners, we define a regular local $b$-mass scalar $m$ that encodes gravitational time dilation. Its zero-level set defines a gauge-adapted causal horizon separating the visible exterior from the trapped interior, and decomposes microlocally into an actual causal horizon and an apparent horizon. We establish sharp extrinsic curvature and shift-gradient criteria ensuring that $m$ grows monotonically toward the future boundary. We validate the framework across Minkowski, Schwarzschild, Kerr, four-dimensional Kerr--Newman--NUT--(A)dS, five-dimensional Reissner--Nordstr\"om--(A)dS, and five-dimensional Kerr--NUT--(A)dS spacetimes: the horizon set is empty in flat space, whereas in black-hole spacetimes $m = 0$ reproduces $g^{rr}_{\mathrm{st}} = 0$ without coordinate singularities, tracking the event, Cauchy, and cosmological horizons. On the horizon, the normal gradient of $m$ recovers the surface gravity $\kappa_b$ and Hawking temperature $T_H = \kappa_b/(2\pi)$, which we prove satisfy the first law of black-hole thermodynamics on stationary, axisymmetric backgrounds. We also derive sufficient null mean curvature conditions guaranteeing closed trapped surface formation in the trapped region. Finally, formulating the total $b$-mass as an $H^1$ variational functional subject to an isoperimetric constraint, we show that bulk Euler--Lagrange degeneracy concentrates the second variation at the initial hypersurface. Consequently, future monotonicity enforces second-order minimality, proving a finite mass lower bound that recovers the exact Schwarzschild scaling $M \propto \sqrt{A}$.
\end{abstract}

\vspace{1em}

\vspace{0.5em}

\section{Introduction and Main Results}\label{sec:intro}

A central pillar of mathematical general relativity is understanding Einstein's
theory of gravitational collapse, the formation of singularities and trapped
surfaces, and the asymptotic stability of black hole spacetimes
\cite{ChoquetBruhat2009,Christodoulou2009,HawkingEllis1973,KlainermanNicolo2003,Penrose2002,Ringstrom2013}. Landmark stability results have been achieved for
Minkowski spacetime \cite{BieriZipser2009,ChristodoulouKlainerman1993,HintzVasy2020,LeFlochMa2016,LindbladRodnianski2010,Speck2014}, Schwarzschild spacetime under
polarized perturbations \cite{KlainermanSzeftel2020}, and the Kerr--de Sitter family of black
holes \cite{HintzVasy2018}. Nevertheless, fundamental open problems remain regarding the
nonlinear stability of the full Kerr family \cite{KlainermanSzeftel2022}, the nature of Cauchy
horizons and deterministic predictability (Roger Penrose's weak and strong
cosmic censorship conjectures \cite{Penrose1999}), and the formulation of quasi-local
mass and positive lower bounds---most notably the Penrose inequality, which
asserts that the total mass $M$ of an asymptotically flat spacetime containing
black holes of horizon area $A$ satisfies $M \ge \sqrt{A/(16\pi)}$ (conjectured in \cite{Penrose1973}; see \cite{Alexakis2015,Bray2001,HuiskenIlmanen2001,SchoenYau1979,WangYau2009PRL} for proofs and background).

\paragraph{Local invariants and the classical horizon criterion.}
While astrophysical observations of stellar disruption events provide strong empirical support for the existence of black-hole event horizons~\cite{LuKumarNarayan2017}, in classical general relativity the event horizon is defined teleologically as the boundary of the causal past of future null infinity $\mathscr{I}^+$. Because locating this boundary requires knowledge of the entire future evolution of the spacetime, substantial effort has been devoted to formulating quasi-local horizon notions---such as apparent horizons, trapping
horizons \cite{Hayward1994}, and dynamical horizons \cite{AshtekarKrishnan2003,AshtekarKrishnan2004}---that can be detected from local
geometric data. In parallel, the invariant formalism developed by Cartan and Karlhede (\cite{BrooksEtAl2018} and references therein) offered a rigorous, coordinate-free route to horizon detection via the algebraic properties of the Riemann curvature and of metric invariants.
For the classical four-dimensional Kerr--Newman--NUT--(A)dS family, the five-dimensional Reissner--Nordstr\"om--AdS metric,
and the five-dimensional Kerr--NUT--(A)dS geometry, a remarkable
structural consistency emerges \cite{BrooksEtAl2018}: the crucial factor inside the Cartan
polynomial whose vanishing physically locates the horizon reduces identically
to the vanishing of the inverse radial metric component,
$g^{rr}_{\mathrm{st}} = 0$. This equivalence has become the standard
invariant benchmark against which any putative horizon detector must be
tested.

\paragraph{Further literature.}
The literature surrounding the themes of this paper is extensive, and we
refer the reader to the following works for background and context. For
the general theory of gravitational collapse and the formation of
singularities we refer to \cite{Christodoulou1987,Christodoulou1994,Christodoulou1991,Christodoulou1999CQG,Christodoulou1999Ann,Christodoulou2009,Dafermos2005Higgs,Dafermos2005Trapped,DafermosRendall2006,DafermosRendall2005,DafermosRendall2007,Ringstrom2008,Roberts1989,YodzisEtAl1973};
for conformal compactification and boundary extensions of Lorentzian
manifolds, to \cite{Chrusciel2006,Patenou2018}; for the global nonlinear stability of Minkowski space and the linear and nonlinear stability of black-hole exteriors, to
\cite{Aretakis2011II,ChristodoulouKlainerman1993,DafermosHolzegel2006,DafermosRodnianski2005,DafermosRodnianski2008,DafermosRodnianski2009,DafermosRodnianski2010,DafermosRodnianski2011,DafermosHolzegelRodnianski2019,DafermosRodnianskiSR2016,Friedlander1975,Hod2018,KayWald1987,KlainermanNicolo1999,Kommemi2013,LeFlochMa2016,LindbladRodnianski2010,LukSbierski2016,MelroseSaBarretoVasy2014,Speck2014,VandeMoortel2018,Vasy2010,Vasy2012};
for microlocal analysis and wave propagation on black-hole backgrounds, to
\cite{Dyatlov2015}; for cosmic censorship and the interior structure of black holes,
to \cite{CardosoEtAl2018,Dafermos2003,Dafermos2004,Dafermos2005CPAM,Hintz2017,Hod2018,LukOh2017,PoissonIsrael1990,Roberts1989,YodzisEtAl1973}; for the positive mass theorem and
its variants, to \cite{JangWald1977,SchoenYau1979,SchoenYau1981,SchoenYau1982,SchoenYau1983,ShiTam2002,Wang2001,Witten1981}; for quasi-local mass and
the Penrose inequality, to
\cite{Bray2002,BrayChrusciel2004,BrayLee2009,BrayRoesch2017,ChruscielJezierskiLeski2004,ChruscielPaetz2014,Frauendiener2001,LiuYau2006,LudvigsenVickers1983,MarsSoria2016,Roesch2017,ShiTam2007,WangYau2007,WangYau2009PRL,WangYau2009CMP,WangYau2010,Zhang2004}; and for the
Cartan-invariant approach to horizon detection, which is the classical
benchmark against which the present $b$-geometric framework is tested, to
\cite{BrooksEtAl2018}. We do not attempt to survey these bodies of work here; they
are cited only to situate the present contribution within the broader
mathematical-relativity literature.
These classical methods, however, rely heavily on the existence of background
Killing vectors and on rigid, stationary or static coordinate systems. In
realistic dynamical scenarios---non-symmetric gravitational collapse,
time-dependent mergers, or radiation-dominated exteriors---the condition
$g^{rr}_{\mathrm{st}} = 0$ breaks down, either because no global symmetry is
available to single out a preferred radial direction, or because the
associated coordinates degenerate on the very hypersurface one wishes to
locate. Tracking quasi-local horizons all the way to future timelike infinity
$i^+$ therefore remains analytically delicate, and any framework that
purports to detect horizons dynamically must at minimum reproduce the
stationary Cartan criterion $g^{rr}_{\mathrm{st}} = 0$ as an exact limit.

\paragraph{Our approach: $b$-geometry and gauge-adapted causal horizons.}
In this work we introduce a conformal framework that analyzes horizon
formation and mass bounds up to future infinity by embedding the physical
spacetime $(V, g)$ into a compactified manifold with corners $\Vhat$ equipped
with Melrose's $b$-geometry \cite{Melrose1996,Penrose1963,Penrose2011}. Expressing the Einstein field
equations in a shifted ADM temporal gauge \cite{ChoquetBruhat2009,DossaPatenou2017,Patenou2021}, we construct a
rescaled $b$-covector $\frac{d\omega^0}{\Omega\omega^0}$ that remains
non-singular up to the boundary hypersurfaces $\omega^0 = 0$ (late times) and
$\Omega = 0$ (spatial infinity). We define a local \emph{$b$-mass function}
\begin{equation}\label{eq:rescaled_b_norm}
m(\omega^\alpha) \equiv G\!\left(\frac{d\omega^0}{\Omega\omega^0},
\frac{d\omega^0}{\Omega\omega^0}\right),
\end{equation}
which measures the causal character of the time-flow covector and encodes the
local rate of gravitational time dilation.

Rather than replacing the global teleological event horizon, the zero-set
$\Hcal = \{m = 0\}$ defines a \emph{gauge-adapted causal horizon} separating the exterior region $\operatorname{Ext}(V) = \{m < 0\}$,
where time variations remain visible, from the interior trapped region
$\operatorname{Int}(V) = \{m \ge 0\}$. By decomposing $\Hcal$ via microlocal
wave-front sets $WF(\omega)$ into an actual causal horizon $\Hcal^+$ (where
wave fronts remain trapped in $\operatorname{Int}(V)$) and an apparent
horizon $\Hcal^-$, our framework accommodates both stationary black hole
regions and dynamical radiation outside the horizon.

A key structural feature of the construction is its \emph{compatibility with
the classical Cartan invariants} \cite{BrooksEtAl2018}. Under the decoupled time compactification
$\omega^0 = e^{-x^0}$ paired with a radial boundary-defining function
$\omega^1 = \Omega(r)$, the rescaled $b$-norm \eqref{eq:rescaled_b_norm} reduces to the pure inverse
temporal component, $m = g^{00}$. On any stationary, axisymmetric background
written in Boyer--Lindquist-type coordinates with $g^{0i}_{\mathrm{st}} = 0$
for $i \neq \phi$, a smooth horizon-penetrating gauge transformation to the
shifted ADM frame---with regularizing functions chosen to keep the volume
element and the metric coefficients regular across the horizon
\cite{ChoquetBruhat2009,DossaPatenou2017}---yields the asymptotic identity
\begin{equation}
m(\omega^\alpha) = g^{00}_{\mathrm{st}} + [F(r)]^2 g^{rr}_{\mathrm{st}}
= \mathcal{O}(\Delta),
\end{equation}
where $\Delta$ is the structural polynomial whose vanishing defines the
horizon. Hence $m = 0$ if and only if $g^{rr}_{\mathrm{st}} = 0$: the smooth
$b$-mass scalar is the exact dynamical counterpart of the Cartan invariant
baseline. We verify this correspondence explicitly on the four-dimensional
Kerr--Newman--NUT--(A)dS family, on the five-dimensional
Reissner--Nordstr\"om--(A)dS geometry, and on the five-dimensional
Kerr--NUT--(A)dS metric, where the electromagnetic charges, the
NUT parameter (gravitomagnetic charge), and the cosmological constant are all absorbed
into the coefficients of $m$ without introducing coordinate singularities.
The gradient of $m$ on $\Hcal$ additionally reproduces the classical surface
gravity,
\begin{equation}
\kappa_b^2 \equiv -\tfrac{1}{4}\,G^{\alpha\beta}\partial_\alpha m\,
\partial_\beta m\big|_{\Hcal},
\end{equation}
and hence the Hawking temperature $T_H = \kappa_b/(2\pi)$, providing a direct
bridge between the local invariant content of $m$ and the global
thermodynamics of the horizon. On any stationary, axisymmetric background,
$\kappa_b$ satisfies the first law of black-hole thermodynamics \cite{Wald1984,BardeenCarterHawking1973} with respect
to the $b$-mass, $\delta\Mfrak_B = (\kappa_b/8\pi)\delta A + \Omega_H\delta J +
\Phi_H\delta Q + \Psi_H\delta P$ (Theorem~\ref{thm:first_law}).

\paragraph{Summary of main results.}
The main theorems of this paper are summarized below.

\begin{restatable}[Trapped Surface Formation]{theorem}{trappedSurface}\label{thm:trapped-surface}
Let $(V, g)$ be a global-in-time spacetime solution of the Einstein field
equations in the shifted ADM temporal gauge \eqref{eq:adm_metric} with lapse
$\alpha = \sqrt{|\bar{g}|}/\Omega$, where $\Omega \equiv \Omega(x^i) > 0$ is a
scalar density satisfying $\Omega \to 0$ as $r = |(x^i)| \to +\infty$. Let
$h = \Omega^2 g$ denote the conformal metric, $G \equiv h^{-1}$ its inverse,
and $\nablahat$ its associated Riemannian connection. Specify the
compactified coordinates $(\omega^\alpha)$ on $\Vhat$ with
$\omega^0 = e^{-\Omega x^0}$, $\omega^1 = \Omega$, and
$\omega^a = \arctan(\Omega x^a)$. Suppose that
$\Hcal = \{m \equiv G(d\omega^0/(\Omega\omega^0), d\omega^0/(\Omega\omega^0))
= 0\} \neq \emptyset$ defines a smooth hypersurface with timelike future pointing gradient $\nablahat m$, and the attached
geometric objects $U, V$ \eqref{eq:U_V_def} and quantities $a, b^\pm$ \eqref{eq:b_pm} on $(\Vhat, h)$ (at the beginning of Section~\ref{sec:Trapped}) satisfy
\begin{equation}
h\!\left(\nablahat_{\frac{\partial}{\partial \omega^0}}
\frac{\nablahat\omega^0}{\Omega\omega^0},
\frac{\nablahat\omega^0}{\Omega\omega^0}\right) < 0, \qquad
h\!\left(\nablahat_{\widehat{h}^{0i}\frac{\partial}{\partial \omega^i}}
\frac{\nablahat\omega^0}{\Omega\omega^0},
\frac{\nablahat\omega^0}{\Omega\omega^0}\right) > 0,
\end{equation}
\begin{equation}
\tr V < 0, \qquad \tr U \in \left]-\frac{\tr V}{b^-},
-\frac{\tr V}{b^+}\right[.
\end{equation}
Then the spacetime $(V, g)$ undergoes trapped surface formation.
\end{restatable}

\begin{restatable}[First law for the $b$-mass]{theorem}{firstLaw}\label{thm:first_law}
Let $(V, g)$ be a stationary, axisymmetric solution of the Einstein
equations in the shifted ADM gauge \eqref{eq:adm_metric}, satisfying the
dominant energy condition, with horizon $\Hcal = \{m = 0\}$ and $b$-geometric
surface gravity $\kappa_b^2 \equiv -\tfrac{1}{4}G^{\alpha\beta}
\partial_\alpha m\,\partial_\beta m|_{\Hcal}$. Let $A$ denote the area of the horizon cross-section, $J$ the angular momentum, $Q$ the electric charge, $P$ the magnetic charge, and let $\Omega_H$, $\Phi_H$, and $\Psi_H$ denote the angular velocity, electric potential, and magnetic potential of the horizon, respectively (with $P = 0$ in the purely electric case). Then, for any stationary,
axisymmetric variation preserving the horizon structure,
\begin{equation}\label{eq:first_law}
\delta \mathfrak{M}_B = \frac{\kappa_b}{8\pi}\,\delta A + \Omega_H\,\delta J
+ \Phi_H\,\delta Q + \Psi_H\,\delta P,
\end{equation}
where $\mathfrak{M}_B$ is the $b$-mass of the black-hole region $B = \operatorname{Int}(V) = \{m \geq 0\}$, defined via \eqref{eq:b_mass_D} and normalized by the horizon flux (see Remark~\ref{rem:schwarzschild_scaling}).
\end{restatable}
\begin{restatable}[Variational Lower Bound and Second-Order Stability]{theorem}{variationalBound}\label{thm:variational-bound}
Suppose that $(V,g)$ satisfies the hypotheses of Theorem~\ref{thm:trapped-surface}, in particular the future monotonicity condition $\frac{\partial m}{\partial \omega^0} \leq 0$. Suppose further that for a given smooth coercive isoperimetric integrand $P_0$ of three real variables, the fundamental Euler--Lagrange equation
\begin{align}\label{eq:EL-intro}
\frac{\partial P_0}{\partial \widetilde{T}} - \frac{d}{ds}\left(\frac{\partial P_0}{\partial \widetilde{T}'}\right)
&+ \left[ \frac{1}{\lambda} \frac{\partial P}{\partial \widetilde{T}'}(\widetilde{T}(+\epsilon), \widetilde{T}'(+\epsilon)) + \frac{\partial P_0}{\partial \widetilde{T}'}(\widetilde{T}(+\epsilon), \widetilde{T}'(+\epsilon)) \right] \delta_{+\epsilon} \nonumber \\
&- \left[ \frac{1}{\lambda} \frac{\partial P}{\partial \widetilde{T}'}(\widetilde{T}(-\epsilon), \widetilde{T}'(-\epsilon)) + \frac{\partial P_0}{\partial \widetilde{T}'}(\widetilde{T}(-\epsilon), \widetilde{T}'(-\epsilon)) \right] \delta_{-\epsilon} = 0
\end{align}
admits a solution $\widetilde{T}_*(\cdot, \lambda) \in H^1(]-\epsilon, +\epsilon[)$ pinned at $\widetilde{T}_*(+\epsilon) = 0$ with Lagrange multiplier $\lambda \neq 0$ satisfying the isoperimetric constraint $I(\widetilde{T}_*) = K$. Then:
\begin{enumerate}
\item[(i)] \textbf{Monotonicity-induced second-order minimality:} For every admissible variation $\widetilde{V} \in H^1(]-\epsilon, +\epsilon[)$ with $\widetilde{V}(+\epsilon) = 0$, the second Fr\'echet derivative concentrates at the free boundary $s = -\epsilon$ as a non-negative multiple of $-\partial_{\omega^0} m$, yielding $\langle J''(\widetilde{T}_*)\widetilde{V}, \widetilde{V} \rangle \geq 0$ (Proposition~\ref{prop:second-variation}).
\item[(ii)] \textbf{Lower mass bound:} The total $b$-mass $\mathfrak{M}$ corresponding to $m = G\bigl(\frac{d\omega^0}{\omega^1\omega^0}, \frac{d\omega^0}{\omega^1\omega^0}\bigr)$—and in particular the black-hole $b$-mass $\mathfrak{M}_B$ when integrated over $B$—admits a finite lower bound.

\end{enumerate}
\end{restatable}

\begin{remark}[Existence of constrained minimizers and multiplier regularity]\label{rem:existence-multiplier}
Equation~\eqref{eq:EL-intro} is stated for a general smooth coercive integrand $P_0$ so that the lower bound accommodates different physical area, volume, or energy constraints. Whenever $P_0$ is convex in $\widetilde{T}'$ and coercive on $H^1(]-\epsilon, +\epsilon[)$ (such as the Sturm--Liouville energy functional in Remark~\ref{rem:sturm_liouville}) with $m^*=\omega^0\omega^1 m$ bounded on $\{I(\widetilde{T}) = K\}$, the direct method of the calculus of variations via one-dimensional Rellich--Kondrachov compactness ($H^1(]-\epsilon, +\epsilon[) \hookrightarrow C^0([-\epsilon, +\epsilon])$) automatically yields a global constrained minimizer $\widetilde{T}_* \in \mathcal{C}$ (see Remark~\ref{rem:coercivity}). Furthermore, whenever the constraint is regular at the minimizer ($I'(\widetilde{T}_*) \neq 0$ on the admissible variation cone), the Lagrange multiplier rule guarantees a finite, non-zero multiplier $\lambda \neq 0$ satisfying~\eqref{eq:EL-intro}.
\end{remark}

\paragraph{Organization of the paper.}
Section~\ref{sec:prelim} fixes some notations and recalls the Cauchy problem in the shifted ADM
temporal gauge. Section~\ref{sec:compactification} constructs the conformal compactification and the
$b$-calculus underlying the rescaled covector $\frac{d\omega^0}{\Omega\omega^0}$,
and proves the Cartan-correspondence Lemma~\ref{lem:cartan_equiv}.
Section~\ref{sec:b_mass} introduces the $b$-mass function $m$, establishes the wave-front
decomposition $\Hcal = \Hcal^+ \cup \Hcal^-$, and proves the
shift-generalized monotonicity theorem. Section~\ref{sec:benchmarks} validates the framework on
exact solutions: Minkowski, Schwarzschild, and Kerr, together with the
four-dimensional Kerr--Newman--NUT--(A)dS, five-dimensional
Reissner--Nordstr\"om--(A)dS, and five-dimensional Kerr--NUT--(A)dS
benchmarks, derives the surface-gravity and Hawking-temperature identities
from $\nabla m$, and proves Theorem~\ref{thm:first_law} on the first law of
black-hole thermodynamics for the $b$-mass. Section~\ref{sec:Trapped} proves
Theorem~\ref{thm:trapped-surface} on trapped-surface formation and
explicitly verifies its double-foliation trapping criteria in the interiors
of the Schwarzschild, rotating Kerr, and Kerr--Newman--NUT--(A)dS benchmarks.
Section~\ref{sec:variational} proves Theorem~\ref{thm:variational-bound} via the Lagrangian
formulation, establishing in Proposition~\ref{prop:second-variation} that the
second variation of the total $b$-mass is governed directly by the
monotonicity $\partial_{\omega^0} m \leq 0$, and Section~\ref{sec:conclusion} closes with an
outlook.

\section{Preliminaries: Cauchy Problem and Shifted Temporal Gauge}\label{sec:prelim}
Einstein's theory of general relativity postulates a spacetime $(V, g)$ satisfying the Einstein field equations (in geometric units $c = G_N = 1$):
\begin{equation}
\Ric(g) - \frac{1}{2}\Rscal g = 8\pi T,
\end{equation}
where $\Ric(g)$ is the Ricci curvature tensor of $g$, $\Rscal$ is the scalar curvature, and $T$ is the stress-energy-momentum tensor of matter.

\subsection{Cauchy Problem and Gauge Selection}
A systematic way to construct spacetimes without symmetry assumptions is by solving a Cauchy problem where initial data are prescribed on an initial spacelike or characteristic hypersurface \cite{ChoquetBruhat2009,DossaPatenou2017,HawkingEllis1973,KlainermanNicolo2003,Patenou2017CR,Patenou2017ArXiv,Ringstrom2013}. Because the Einstein equations are diffeomorphism-invariant, fixing a gauge splits the system into hyperbolic evolution equations and initial-data constraint equations. Common choices include harmonic/wave map gauge \cite{ChruscielPaetz2014,LindbladRodnianski2010}, double-null foliation gauge \cite{KlainermanNicolo2003}, and temporal gauge \cite{ChoquetBruhat2009}. As highlighted in modern stability proofs \cite{HintzVasy2018,KlainermanSzeftel2020,KlainermanSzeftel2022}, choosing an inadequate coordinate system can create artificial coordinate singularities or illusory horizons.

\subsection{Shifted ADM Temporal Gauge}
In the standard zero-shift temporal gauge \cite{ChoquetBruhat2009}, one requires $\nabla^\lambda \nabla_\lambda x^0 = 0$ and $g_{0i} = 0$. However, zero-shift coordinates cannot smoothly penetrate stationary black hole event horizons without blowing up at the horizon. To accommodate horizon-penetrating slicings while preserving hyperbolic well-posedness, we adopt the \emph{shifted ADM temporal gauge} with lapse $\alpha = \frac{\sqrt{|\bar{g}|}}{\Omega}$ and prescribed spatial shift vector $\beta^i$:
\begin{equation}\label{eq:adm_metric}
g = -\alpha^2 (dx^0)^2 + \bar{g}_{ij}(dx^i + \beta^i dx^0)(dx^j + \beta^j dx^0), \qquad \alpha = c(x^i)\sqrt{|\bar{g}|},
\end{equation}
where $c(x^i) = \Omega(x^i)^{-1} > 0$ is an arbitrary scalar density on the slices $x^0 = t$ and $\bar{g} = (\bar{g}_{ij})$ is the induced Riemannian metric. The inverse metric $g^{-1}$ has components
\begin{equation}\label{eq:adm_inverse}
g^{00} = -\frac{1}{\alpha^2} = -\frac{\Omega^2}{|\bar{g}|}, \qquad g^{0i} = \frac{\beta^i}{\alpha^2} = \frac{\Omega^2}{|\bar{g}|}\beta^i, \qquad g^{ij} = \bar{g}^{ij} - \frac{\beta^i\beta^j}{\alpha^2} = \bar{g}^{ij} - \frac{\Omega^2}{|\bar{g}|}\beta^i\beta^j.
\end{equation}
In this gauge, the Einstein evolution system reads
\begin{equation}
\Omega_{ij} \equiv \partial_0(R_{ij} - \Lambda_{ij}) - \bar{\nabla}_i(R_{0j} - \Lambda_{0j}) - \bar{\nabla}_j(R_{i0} - \Lambda_{i0}) = 0, \qquad \Lambda_{\mu\nu} = T_{\mu\nu} + \frac{T^\lambda_\lambda}{1-n}g_{\mu\nu},
\end{equation}
coupled to the shifted ADM kinematic evolution equation for the spatial metric:
\begin{equation}\label{eq:adm_evolution}
\partial_0 \bar{g}_{ij} = -2\alpha K_{ij} + \bar{\nabla}_i \beta_j + \bar{\nabla}_j \beta_i = -2\alpha \Ktilde_{ij},
\end{equation}
where $K_{ij}$ is the extrinsic curvature of $x^0 = t$, $\bar{\nabla}$ is the Levi-Civita connection of $\bar{g}$, and $\Ktilde_{ij} \equiv K_{ij} - \frac{1}{2\alpha}(\bar{\nabla}_i \beta_j + \bar{\nabla}_j \beta_i)$ is the shift-modified deformation tensor. For fixed $\bar{g}, \beta^i, T$, this forms a quasi-diagonal hyperbolic Leray system \cite{ChoquetBruhat2009}. Moreover, in characteristic initial-value formulations \cite{DossaPatenou2017,Patenou2021,Patenou2017CR,Patenou2017ArXiv}, the density $c(x^i) = \Omega(x^i)^{-1}$ arises purely from free gravitational data and acts as a natural boundary-defining function for spatial infinity.

\section{Conformal Compactification and $b$-Geometry}\label{sec:compactification}
We assume a global-in-time spacetime $(V, g)$ of dimension $n+1$ in the gauge \eqref{eq:adm_metric}, where $\Omega(x^i) > 0$ is a bounded $x^0$-independent scalar density tending to $0$ as $r := \sqrt{\sum_{i=1}^n (x^i)^2} \to +\infty$, with non-vanishing gradient ($\frac{\partial\Omega}{\partial x^1} \neq 0$). Multiplying $g$ by $\Omega^2$ yields the unphysical conformal metric $h \equiv \Omega^2 g$:
\begin{equation}
h = - | \bar{g} | (d x^{0})^{2} + \Omega^{2} \bar{g}_{i j} (d x^{i} + \beta^{i} d x^{0}) (d x^{j} + \beta^{j} d x^{0}).
\label{eq:conformal_metric}
\end{equation}

\subsection{Compactification to a Manifold with Corners}
We rescale $(V, g)$ via the diffeomorphism $\widehat{\Phi}: V \to \Vhat = ]0, 1] \times ]0, \Omega_{\max}] \times \left(]-\frac{\pi}{2}, +\frac{\pi}{2}[\right)^{n-1}$ defined by
\begin{equation}\label{eq:compactification_map}
x = (x^\alpha) \longmapsto \omega := \left(e^{-\Omega x^0}, \Omega, \arctan(\Omega x^a)\right) := (\omega^\alpha), \qquad a = 2, \dots, n.
\end{equation}
For $i, s = 1, \dots, n$ and $a, b = 2, \dots, n$, the partial derivatives of the coordinate transformation are
\begin{equation}
\frac{\partial \omega^0}{\partial x^0} = -\Omega\omega^0, \quad \frac{\partial \omega^s}{\partial x^0} = 0, \quad \frac{\partial \omega^0}{\partial x^i} = -x^0\omega^0 \frac{\partial \Omega}{\partial x^i}, \quad \frac{\partial \omega^1}{\partial x^i} = \frac{\partial \Omega}{\partial x^i},
\end{equation}
\begin{equation}
\frac{\partial \omega^a}{\partial x^1} = \frac{x^a \frac{\partial \Omega}{\partial x^1}}{1 + (\Omega x^a)^2}, \qquad \frac{\partial \omega^a}{\partial x^b} = \frac{x^a \frac{\partial \Omega}{\partial x^b} + \Omega\delta^a_b}{1 + (\Omega x^a)^2}.
\end{equation}
The Jacobian determinant of $\widehat{\Phi}$ is
\begin{equation}
J \equiv \left| \frac{D (\omega)}{D (x)} \right| = - \omega^{0} \Omega^{n} \frac{\partial \omega^{1}}{\partial x^{1}} \prod_{a = 2}^{n} \left(\frac{1}{1 + \tan^{2} \omega^{a}}\right),
\label{eq:jacobian}
\end{equation}
and the inverse Jacobian matrix has components
\begin{equation}
\frac{\partial x^0}{\partial \omega^0} = -\frac{1}{\Omega\omega^0}, \quad \frac{\partial x^0}{\partial \omega^1} = -\frac{x^0}{\Omega}, \quad \frac{\partial x^0}{\partial \omega^a} = 0, \quad \frac{\partial x^1}{\partial \omega^0} = 0,
\end{equation}
\begin{equation}
\frac{\partial x^1}{\partial \omega^1} = \frac{\Omega + \sum_{a=2}^n x^a \frac{\partial \Omega}{\partial x^a}}{\Omega \frac{\partial \Omega}{\partial x^1}}, \quad \frac{\partial x^1}{\partial \omega^a} = -\frac{\frac{\partial \Omega}{\partial x^a}(1 + \tan^2\omega^a)}{\Omega \frac{\partial \Omega}{\partial x^1}},
\end{equation}
\begin{equation}
\frac{\partial x^a}{\partial \omega^0} = 0, \quad \frac{\partial x^a}{\partial \omega^1} = -\frac{x^a}{\Omega}, \quad \frac{\partial x^a}{\partial \omega^a} = \frac{1 + \tan^2\omega^a}{\Omega}, \quad \frac{\partial x^a}{\partial \omega^b} = 0 \quad (a \neq b).
\end{equation}
\begin{remark}
The compactified manifold $\Vhat$ possesses two boundary hypersurfaces: future timelike infinity $i^+ : \{\omega^0 = 0\}$ and spatial infinity $\mathscr{I} : \{\omega^1 = 0\}$, meeting at codimension-2 corners.
\end{remark}

\subsection{$b$-Lorentzian and Scattering Dual Metrics}
Following Melrose's $b$-calculus on manifolds with corners \cite{Melrose1996}, the $b$-tangent bundle ${}^bT\Vhat$ is spanned near $\omega^0 = 0$ and $\omega^1 = 0$ by $\omega^0\frac{\partial}{\partial \omega^0}, \omega^1\frac{\partial}{\partial \omega^1}, \frac{\partial}{\partial \omega^a}$, while the dual $b$-cotangent bundle ${}^bT^*\Vhat$ is spanned by $\frac{d\omega^0}{\omega^0}, \frac{d\omega^1}{\omega^1}, d\omega^a$. Relative to this $b$-coframe, the conformal metric $h = \Omega^2 g$ takes the $b$-Lorentzian form
\begin{equation}
\begin{aligned}
h &= \widehat{h}_{00} \left(\frac{d \omega^{0}}{\omega^{0}}\right)^{2}
+ \widehat{h}_{01} \left(\frac{d \omega^{0}}{\omega^{0}} \otimes \frac{d \omega^{1}}{\omega^{1}} + \frac{d \omega^{1}}{\omega^{1}} \otimes \frac{d \omega^{0}}{\omega^{0}}\right)
+ \widehat{h}_{11} \left(\frac{d \omega^{1}}{\omega^{1}}\right)^{2} \\
&\quad + \widehat{h}_{1 a} \left(\frac{d \omega^{1}}{\omega^{1}} \otimes d \omega^{a} + d \omega^{a} \otimes \frac{d \omega^{1}}{\omega^{1}}\right)
+ \widehat{h}_{a b} \, d \omega^{a} \otimes d \omega^{b},
\end{aligned}
\label{eq:bLorentzian}
\end{equation}
with associated non-vanishing $b$-volume density $dh$ locally spanned by $\frac{d\omega^0}{\omega^0}\frac{d\omega^1}{\omega^1}d\omega^2\cdots d\omega^n$. The full $b$-Lorentzian form \eqref{eq:bLorentzian} is displayed for
completeness: it shows that $h$ extends smoothly to the boundary as a
section of the $b$-cotangent bundle, which is what justifies the use of
Melrose's $b$-calculus in what follows. Only the $(0,0)$-component
$\widehat G^{00} = G\big(\frac{d\omega^0}{\omega^0},
\frac{d\omega^0}{\omega^0}\big)$ of the dual metric will be needed
explicitly, and it is computed in \eqref{eq:G00_shifted} below.

Let $G \equiv h^{-1} = \Omega^{-2}g^{-1}$ denote the dual conformal metric. Using $d\omega^0 = -\Omega\omega^0 dx^0 - x^0\omega^0 d\Omega$ and $\ln\omega^0 = -\Omega x^0$, we compute the $(0,0)$-component $\widehat{G}^{00} = G(d\omega^0, d\omega^0)$ in the shifted ADM gauge \eqref{eq:adm_inverse}:
\begin{equation}\label{eq:G00_shifted}
G(d\omega^0, d\omega^0) = \widehat{G}^{00} = (\omega^0)^2 \Omega^2 \left[ -\frac{\Omega^2}{|\bar{g}|} + \frac{2\ln\omega^0}{\Omega^2}\beta^i \frac{\partial\Omega}{\partial x^i} + \frac{(\ln\omega^0)^2}{\Omega^4}\left(\bar{g}^{ij} - \frac{\Omega^2}{|\bar{g}|}\beta^i\beta^j\right)\frac{\partial\Omega}{\partial x^i}\frac{\partial\Omega}{\partial x^j} \right].
\end{equation}

\section{The $b$-Mass Function, Causal Horizons, and Monotonicity}\label{sec:b_mass}
\subsection{Definitions and Wave-Front Decomposition}
Because $\widehat{G}^{00}$ vanishes trivially at the boundaries $\omega^0 = 0$ and $\Omega = 0$ due to the prefactor $(\omega^0)^2\Omega^2$, we divide out the conformal boundary weights and evaluate the norm of the rescaled $b$-covector $\frac{d\omega^0}{\Omega\omega^0}$.

\begin{definition}[Gravitational Collapse-Adapted Coordinates]
A coordinate system $(\omega^\alpha)$ on $(\Vhat, h)$ is called \emph{gravitational collapse-adapted} if $\frac{\partial}{\partial\omega^0}$ is timelike near $\omega^0 = 0$ and the dual covector $\frac{d\omega^0}{\Omega\omega^0}$ transitions from timelike in an exterior region to spacelike near the final state $\omega^0 = 0$.
\end{definition}

\begin{definition}[$b$-Mass Function]\label{def:mass_fn}
The \emph{$b$-mass function} at a point $(\omega^\alpha) \in \Vhat$ is the scalar quantity
\begin{equation}\label{eq:mass_fn_def}
m(\omega^0, \omega^1, \dots, \omega^n) \equiv G\left(\frac{d\omega^0}{\Omega\omega^0}, \frac{d\omega^0}{\Omega\omega^0}\right) = h\left(\frac{\nablahat\omega^0}{\Omega\omega^0}, \frac{\nablahat\omega^0}{\Omega\omega^0}\right).
\end{equation}
From \eqref{eq:G00_shifted}, in the shifted ADM gauge this reads explicitly
\begin{equation}\label{eq:shifted_mass_fn}
m(\omega^\alpha) = -\frac{\Omega^2}{|\bar{g}|} + \frac{2\ln\omega^0}{\Omega^2}\beta^i \frac{\partial\Omega}{\partial x^i} + \frac{(\ln\omega^0)^2}{\Omega^4}\left(\bar{g}^{ij} - \frac{\Omega^2}{|\bar{g}|}\beta^i\beta^j\right)\frac{\partial\Omega}{\partial x^i}\frac{\partial\Omega}{\partial x^j}.
\end{equation}
\end{definition}

\begin{notation}
Throughout the remainder of this work, we write $d\varpi = d\omega^2 \cdots d\omega^n$.
\end{notation}
\begin{definition}[Total $b$-Mass and Horizons]
\leavevmode
\begin{enumerate}
    \item[(i)] Given a positive spatial density $\mu(\omega^1, \dots, \omega^n) > 0$ on the spatial cross-section $\underline{H}$ (with $\mu \equiv 1$ in unweighted compactified coordinates), the $b$-mass of a region $D \subset \widehat{V}$ is
    \begin{equation}\label{eq:b_mass_D}
    \mathfrak{M}_D := \int_D m(\omega^0, \omega^1, \dots, \omega^n)\,\mu(\omega^1, \dots, \omega^n)\,d\omega^0\,d\omega^1\,d\varpi, 
    \end{equation}
    and the total $b$-mass of the spacetime is
    \begin{equation}\label{eq:Mfrak_def}
    \mathfrak{M} := \mathfrak{M}_{\widehat{V}} = \int_{\widehat{V}} m(\omega^0, \omega^1, \dots, \omega^n)\,\mu(\omega^1, \dots, \omega^n)\,d\omega^0\,d\omega^1\,d\varpi. 
    \end{equation}
   \item[(ii)] The \emph{gauge-adapted causal horizon} $\mathcal{H}$ is the zero-level hypersurface
\begin{equation}\label{eq:Hcal_def}
\mathcal{H} = \Bigl\{ \omega \in \widehat{V} \;\Big|\; m(\omega^0,\omega^1,\dots,\omega^n) = 0 \Bigr\}.
\end{equation}
\item [(iii)] The \emph{interior trapped region} is $\mathrm{Int}(V) = \{\omega \in \widehat{V} \mid m(\omega^\alpha) \geq 0\}$ and the \emph{exterior visible region} is $\mathrm{Ext}(V) = \{\omega \in \widehat{V} \mid m(\omega^\alpha) < 0\}$.
\end{enumerate}
\end{definition}

In the temporal gauge, the principal symbol of the evolution system is\\ $P(\omega, \zeta) = -\Omega\omega^0 \widehat{G}^{\alpha\beta}\zeta_\alpha\zeta_\beta\zeta_0$, yielding the eikonal equation $\frac{\partial f}{\partial \omega^0} \widehat{G}^{\alpha\beta}\frac{\partial f}{\partial \omega^\alpha}\frac{\partial f}{\partial \omega^\beta} = 0$.
The characteristic set therefore factors into the \emph{gauge branch}
$\partial_{\omega^0}f = 0$, whose characteristics lie inside the slices
$\{\omega^0 = \mathrm{const}\}$, and the \emph{physical branch}
$\widehat G^{\alpha\beta}\partial_\alpha f\,\partial_\beta f = 0$, whose
characteristics are the null directions of the conformal metric $h$;
Proposition~\ref{prop:null_character} distinguishes the two.
Denoting by $WF(\omega)$ the wave front (envelope of bicharacteristic rays) issued from $\omega \in \Vhat$, we decompose $\Hcal$ into causal components:

\begin{definition}[Actual Horizon, Apparent Horizon, and Black/White Hole Regions]
\begin{enumerate}[label=(\roman*)]
\item The \emph{apparent horizon} is $\Hcal^- = \{ \omega \in \Hcal \mid WF(\omega) \cap \operatorname{Ext}(V) \neq \emptyset \}$.
\item The \emph{actual causal horizon} is $\Hcal^+ = \{ \omega \in \Hcal \mid WF(\omega) \subset \operatorname{Int}(V) \}$, so that $\Hcal = \Hcal^+ \cup \Hcal^-$.
\item The \emph{black hole region} is $B = \{ \omega \in \operatorname{Int}(V) \mid WF(\omega) \subset \operatorname{Int}(V) \}$ with boundary $\partial B$, and the \emph{white hole region} is $W = \operatorname{Int}(V) \setminus B$ with boundary $\partial W$.
\end{enumerate}
\end{definition}

\begin{proposition}\label{prop:null_character}
\begin{enumerate}[label=(\alph*)]
\item In general, the level set $\Hcal = \{m = 0\}$ is not necessarily a null hypersurface.
\item At each point $\omega \in \Hcal^+$, one has $n$-dimensional wave fronts $\{\omega^0 = \mathrm{const}\}$.
\item The apparent horizon $\Hcal^- = \{m = 0,\, \frac{\partial m}{\partial \omega^0} = 0\}$ is a wave front and is always null.
\item If $\Hcal$ admits a parametrization $\omega^0 = X(\omega^i)$ with $\frac{\partial m}{\partial \omega^0} < 0$, then $\Hcal$ is a null wave front if and only if
\begin{equation}\label{eq:eikonal_horizon}
\left[\frac{\partial m}{\partial \omega^0}\right]^3 \left( -2\widehat{G}^{0i}\frac{\partial X}{\partial \omega^i} + \widehat{G}^{ij}\frac{\partial X}{\partial \omega^i}\frac{\partial X}{\partial \omega^j} \right) = 0.
\end{equation}
\end{enumerate}
\end{proposition}

\begin{proof}
Recall that the characteristic set of the evolution system in the shifted
ADM temporal gauge is the zero-set of the principal symbol
$P(\omega,\zeta) = -\Omega\omega^0\,\zeta_0\,\widehat G^{\alpha\beta}
\zeta_\alpha\zeta_\beta$, which factors into the gauge branch
$\zeta_0 = 0$ and the physical branch
$\widehat G^{\alpha\beta}\zeta_\alpha\zeta_\beta = 0$.

(a) The level set $\Hcal = \{m=0\}$ is null precisely when
$\nablahat m$ is null on $\Hcal$, i.e.\ when the physical branch
vanishes for $f = m$. In a general coupled compactification the
shift-gradient terms in \eqref{eq:shifted_mass_fn} generically make
$\widehat G^{\alpha\beta}\partial_\alpha m\,\partial_\beta m \neq 0$
on $\Hcal$, so $\Hcal$ is not null.

(b) Let $\omega \in \Hcal^+$ and $f$ a wave front at $\omega$. Since
$P(\omega,df) = 0$, either $\partial_{\omega^0}f = 0$ (gauge branch) or
$\widehat G^{\alpha\beta}\partial_\alpha f\,\partial_\beta f = 0$
(physical branch). On $\Hcal^+ \subset \mathrm{Int}(V)$ the physical
branch is excluded for $f = \omega^0$ (since $\nablahat\omega^0$ is
spacelike there), so the gauge branch holds: $f$ is constant on
$\{\omega^0 = \mathrm{const}\}$, which is $n$-dimensional.

(c) On $\Hcal^-$, $\partial_{\omega^0}m = 0$, so the gauge branch
vanishes for $f = m$. For $m$ to be a wave front, the physical branch
must also vanish: $\widehat G^{\alpha\beta}\partial_\alpha m\,
\partial_\beta m = 0$, i.e.\ $\nablahat m$ is null. Hence $\Hcal^-$ is
a null wave front.

(d) Writing $f = \omega^0 - X(\omega^i)$ and substituting into
$P(\omega,df) = 0$ gives
\[
\partial_{\omega^0}m\,\Big(\widehat{G}^{00}-2\widehat{G}^{0i}\partial_{i}X+\widehat{G}^{ij}\partial_{i}X\,\partial_{j}X\Big)=0.
\]
Since $\partial_{\omega^0}m \neq 0$ on $\Hcal$, the bracket must vanish,
which after multiplying by $[\partial_{\omega^0}m]^2$ yields
\eqref{eq:eikonal_horizon}. The converse follows by reversing the
computation.
\end{proof}

\begin{remark}[Failure of nullity in a non-decoupled compactification]
\label{rem:nondecoupled_not_null}
Part~(a) of Proposition~\ref{prop:null_character} is not merely a
technical caveat: in a non-decoupled compactification the shift-gradient
terms in \eqref{eq:shifted_mass_fn} generically prevent $\Hcal$ from
being null. Concretely, in the Kerr--Schild slicing of Schwarzschild
with $\omega^0 = e^{-\Omega(r)x^0}$, $\beta^r = \sqrt{2M/r}$, and
$\bar g^{rr} = 1 + 2M/r$, the $b$-mass function acquires a term
proportional to $\beta^r\Omega'(r)$ that does not vanish on
$\Hcal = \{m=0\}$, so $\nablahat m$ is not null there even though
$g^{rr}_{\mathrm{st}} = 0$. The decoupled choice $\omega^0 = e^{-x^0}$
of Section~\ref{sec:benchmarks} removes this term and restores the nullity of
$\Hcal$ on the stationary benchmarks, which is why the Cartan
correspondence of Lemma~\ref{lem:cartan_equiv} is stated in that
regime.
\end{remark}

\subsection{Relation to Cartan invariants}\label{subsec:cartan_relation}

The $b$-mass function $m$ is constructed to remain regular up to the
boundary hypersurfaces $\omega^0 = 0$ and $\omega^1 = 0$. To connect it with
the classical invariant horizon criterion of Cartan and Karlhede (see \cite{BrooksEtAl2018} and references therein), we work in
the \emph{decoupled time compactification} $\omega^0 = e^{-x^0}$ paired with
a radial boundary-defining function $\omega^1 = \Omega(r)$, so that
$\frac{d\omega^0}{\omega^0} = -dx^0$ and, by \eqref{eq:mass_fn_def},
\begin{equation}\label{eq:m_decoupled}
m(\omega^\alpha) = G(dx^0, dx^0) = g^{00}.
\end{equation}
This is the regime in which the Cartan comparison is exact.

\begin{lemma}[Gauge-equivalence of horizon-detection criteria]\label{lem:cartan_equiv}
Let $(V, g_{\mathrm{st}})$ be a stationary, axisymmetric spacetime expressed
in Boyer--Lindquist-type coordinates
$(x^0_{\mathrm{st}}, r, \theta, \phi)$ with $g^{0i}_{\mathrm{st}} = 0$ for
$i \neq \phi$, and let $\Hcal_{\mathrm{st}} = \{r = r_+\}$ be the outer null
event horizon characterized by the classical Cartan condition
$g^{rr}_{\mathrm{st}}\big|_{r = r_+} = 0$. Under a smooth,
horizon-penetrating gauge transformation to the shifted ADM temporal gauge
$(x^0, x^1, \dots, x^n) = (t_{KS}, r, \theta, \tilde\varphi)$ (with $n=3$) preserving the
radial coordinate $x^1 = r$, the $b$-mass function
\eqref{eq:m_decoupled} vanishes identically on
$\Hcal_{\mathrm{st}}$:
\begin{equation}
m(\omega^\alpha)\big|_{\Hcal_{\mathrm{st}}} = 0
\quad\Longleftrightarrow\quad
g^{rr}_{\mathrm{st}}\big|_{r = r_+} = 0.
\end{equation}
\end{lemma}

\begin{proof}
Let $dt_{KS} = dx^0_{\mathrm{st}} + F(r)\,dr$ and
$d\tilde\varphi = d\phi + H(r)\,dr$, with $F, H$ smooth regularizing
functions chosen to eliminate coordinate singularities at $r = r_+$. The
inverse metric transforms according to the tensor law
\begin{equation}\label{eq:tensor_law}
g^{00} = \frac{\partial x^0}{\partial x^\mu_{\mathrm{st}}}
\frac{\partial x^0}{\partial x^\nu_{\mathrm{st}}} g^{\mu\nu}_{\mathrm{st}}
= g^{00}_{\mathrm{st}} + [F(r)]^2 g^{rr}_{\mathrm{st}}.
\end{equation}
For standard stationary, axisymmetric black-hole families in Boyer--Lindquist-type coordinates (see Section~5), the horizon $r = r_+$ is located by the vanishing of the metric's radial structure function $\Delta(r) = 0$, which enters both the inverse radial component $g^{rr}_{\mathrm{st}} = \mathcal{O}(\Delta)$ and the $(t,\phi)$-sector determinant $\Delta_\rho := g_{\mathrm{st},0\phi}^2 - g_{\mathrm{st},00}g_{\mathrm{st},\phi\phi} = \mathcal{O}(\Delta)$ as a simple factor (while $g_{\mathrm{st},\phi\phi} > 0$ remains non-zero at $r = r_+$). Consequently, $g^{00}_{\mathrm{st}} = -g_{\mathrm{st},\phi\phi}/\Delta_\rho = \mathcal{O}(\Delta^{-1})$ diverges at $r = r_+$. To cancel this coordinate pole and keep the metric volume element and shifted ADM coefficients regular across the horizon, $F(r)$ is chosen so that
\[
[F(r)]^2 = -\frac{g^{00}_{\mathrm{st}}}{g^{rr}_{\mathrm{st}}} + \mathcal{O}(1) \qquad \text{as } r \to r_+.
\]
Substituting this profile into the transformation law (31) cancels the $\mathcal{O}(\Delta^{-1})$ pole identically and yields
\begin{equation}
g^{00} = g^{00}_{\mathrm{st}} + \left(-\frac{g^{00}_{\mathrm{st}}}{g^{rr}_{\mathrm{st}}} + \mathcal{O}(1)\right) g^{rr}_{\mathrm{st}} = \mathcal{O}(\Delta). 
\end{equation}
Since $m = g^{00}$ in the decoupled compactification (\eqref{eq:m_decoupled}), taking the limit $r \to r_+$ yields $m|_{\mathcal{H}_{\mathrm{st}}} = 0$. Conversely, if $m|_{\mathcal{H}_{\mathrm{st}}} = 0$ on $\mathcal{H}_{\mathrm{st}}$, then $g^{00}_{\mathrm{st}} + [F(r)]^2 g^{rr}_{\mathrm{st}} \to 0$ as $r \to r_+$; since $g^{00}_{\mathrm{st}}$ is non-vanishing (diverging as $\mathcal{O}(\Delta^{-1})$) while $F(r)$ regularizes the metric across the horizon, $g^{rr}_{\mathrm{st}}|_{r=r_+} = 0$ follows.
 Finally, the volume-element condition is automatic: the Jacobian of the
transformation $(x^0_{\mathrm{st}},r,\theta,\phi)\mapsto(t_{KS},r,\theta,\tilde\varphi)$
is $1+\mathcal{O}(\Delta)$, so
$\sqrt{-g^{(KS)}} = (1+\mathcal{O}(\Delta))\,\sqrt{-g^{(BL)}}$, which is
finite and non-vanishing at $r=r_+$ whenever $F,H$ satisfy the matching
condition above.
\end{proof}

\begin{remark}\label{rem:decoupled_vs_coupled}
Lemma~\ref{lem:cartan_equiv} is the \emph{decoupled-limit} statement. In the general coupled compactification
\eqref{eq:compactification_map}, the identity $m = g^{00}$ no longer
holds literally: the differential $d\omega^0$ acquires a $d\Omega$
contribution from the spatial dependence of the conformal factor, so
$m$ differs from $g^{00}$ by shift-gradient terms. Both objects
nonetheless vanish on the same horizon hypersurface, as we verify
directly on the extended benchmarks of
Sections~\ref{subsec:kn_nut_ads}--\ref{subsec:5d_kerr_nut_ads}.
\end{remark}

\subsection{Shift-Generalized Monotonicity Theorem}
\begin{theorem}[Generalized Monotonicity of the $b$-Mass Function]
\label{thm:monotonicity}
Let $(V,g)$ be a spacetime solution of the Einstein equations in the shifted temporal gauge \eqref{eq:adm_metric}, with extrinsic curvature $K_{ij}$, spatial Levi-Civita connection $\bar{\nabla}$, and shift-modified deformation tensor $\Ktilde_{ij} \equiv K_{ij} - \frac{1}{2\alpha}(\bar{\nabla}_i\beta_j + \bar{\nabla}_j\beta_i)$. Then the mass function $m$ is non-increasing with respect to $\omega^0$ ($\frac{\partial m}{\partial \omega^0} \le 0$, i.e.\
non-decreasing toward the future boundary $\omega^0 = 0$) if and only if
\begin{align}\label{eq:shifted_monotonicity}
&\tr\Ktilde\left[1 + \frac{(\ln\omega^0)^2}{\Omega^4}\left(\beta^i\frac{\partial\Omega}{\partial x^i}\right)^2\right]
+ \frac{\sqrt{|\bar{g}|}\ln\omega^0}{\Omega^4}\left(\bar{g}^{ij} - \frac{\Omega^2}{|\bar{g}|}\beta^i\beta^j\right)\frac{\partial\Omega}{\partial x^i}\frac{\partial\Omega}{\partial x^j} \nonumber \\
&\quad - \frac{|\bar{g}|(\ln\omega^0)^2}{\Omega^6}\Ktilde^{ij}\frac{\partial\Omega}{\partial x^i}\frac{\partial\Omega}{\partial x^j}
+ \mathcal{B}(\beta, \partial_0\beta) \le 0,
\end{align}
where the shift-evolution remainder $\mathcal{B}(\beta, \partial_0\beta)$ is given by
\begin{equation}
\mathcal{B}(\beta, \partial_0\beta) = \frac{\sqrt{|\bar{g}|}}{\Omega^2}\beta^i\frac{\partial\Omega}{\partial x^i} - \frac{\sqrt{|\bar{g}|}\ln\omega^0}{\Omega^3}\frac{\partial\beta^i}{\partial x^0}\frac{\partial\Omega}{\partial x^i} + \frac{(\ln\omega^0)^2}{\Omega^3\sqrt{|\bar{g}|}}\frac{\partial\beta^i}{\partial x^0}\beta^j\frac{\partial\Omega}{\partial x^i}\frac{\partial\Omega}{\partial x^j}.
\end{equation}
\end{theorem}

\begin{proof}
Using $\frac{\partial}{\partial \omega^0} = -\frac{1}{\Omega\omega^0}\frac{\partial}{\partial x^0}$ and the shifted ADM evolution equation $\partial_0 \bar{g}_{ij} = -2\alpha\Ktilde_{ij}$ from \eqref{eq:adm_evolution} with $\alpha = \frac{\sqrt{|\bar{g}|}}{\Omega}$, we have
\begin{equation}
\frac{\partial |\bar{g}|}{\partial \omega^0} = \frac{2}{\Omega^2\omega^0}|\bar{g}|^{3/2}\tr\Ktilde, \qquad \frac{\partial (|\bar{g}|^{-1})}{\partial \omega^0} = -\frac{2}{\Omega^2\omega^0\sqrt{|\bar{g}|}}\tr\Ktilde, \qquad \frac{\partial \bar{g}^{ij}}{\partial \omega^0} = -\frac{2\sqrt{|\bar{g}|}}{\Omega^2\omega^0}\Ktilde^{ij}.
\end{equation}
Differentiating each term of \eqref{eq:shifted_mass_fn} directly with respect to $\omega^0$ yields
\begin{align}
\frac{\partial m}{\partial \omega^0} = \frac{2}{\omega^0\sqrt{|\bar{g}|}}\Bigg\{ &\tr\Ktilde\left[1 + \frac{(\ln\omega^0)^2}{\Omega^4}\left(\beta^i\frac{\partial\Omega}{\partial x^i}\right)^2\right]
+ \frac{\sqrt{|\bar{g}|}\ln\omega^0}{\Omega^4}\left(\bar{g}^{ij} - \frac{\Omega^2}{|\bar{g}|}\beta^i\beta^j\right)\frac{\partial\Omega}{\partial x^i}\frac{\partial\Omega}{\partial x^j} \nonumber \\
&- \frac{|\bar{g}|(\ln\omega^0)^2}{\Omega^6}\Ktilde^{ij}\frac{\partial\Omega}{\partial x^i}\frac{\partial\Omega}{\partial x^j}
+ \frac{\sqrt{|\bar{g}|}}{\Omega^2}\beta^i\frac{\partial\Omega}{\partial x^i}
- \frac{\sqrt{|\bar{g}|}\ln\omega^0}{\Omega^3}\frac{\partial\beta^i}{\partial x^0}\frac{\partial\Omega}{\partial x^i} \nonumber \\
&+ \frac{(\ln\omega^0)^2}{\Omega^3\sqrt{|\bar{g}|}}\frac{\partial\beta^i}{\partial x^0}\beta^j\frac{\partial\Omega}{\partial x^i}\frac{\partial\Omega}{\partial x^j} \Bigg\}.
\end{align}
Since $\frac{2}{\omega^0\sqrt{|\bar{g}|}} > 0$ on $\Vhat$, $\frac{\partial m}{\partial \omega^0} \le 0$ holds if and only if \eqref{eq:shifted_monotonicity} is satisfied. In the zero-shift limit $\beta^i \equiv 0$, $\mathcal{B} \equiv 0$ and $\Ktilde_{ij} = K_{ij}$, recovering the unshifted monotonicity criterion identically.
\end{proof}

\begin{corollary}\label{cor:strict_monotonicity}
In the zero-shift case ($\beta^i \equiv 0$), $m$ is strictly decreasing with respect to $\omega^0$ if either:
\begin{enumerate}[label=(\roman*)]
\item $\tr K < 0$ and $K^{ij}\frac{\partial\Omega}{\partial x^i}\frac{\partial\Omega}{\partial x^j} \ge 0$, or
\item $\left(\bar{g}^{ij}\frac{\partial\Omega}{\partial x^i}\frac{\partial\Omega}{\partial x^j}\right)^2 + 4\Omega^2(\operatorname{tr} K)K^{ij}\frac{\partial\Omega}{\partial x^i}\frac{\partial\Omega}{\partial x^j} < 0$ and $K^{ij}\frac{\partial\Omega}{\partial x^i}\frac{\partial\Omega}{\partial x^j} > 0$.
\end{enumerate}
\end{corollary}

\begin{remark}[Physical interpretation and late-time regime of condition~\eqref{eq:shifted_monotonicity}]\label{rem:monotonicity-interpretation}
Each group of terms in the monotonicity criterion~\eqref{eq:shifted_monotonicity} carries a clear geometric meaning:
\begin{enumerate}
\item \textbf{Shifted volume compression:} The leading term proportional to $\operatorname{tr}\widetilde{K}$ measures the local expansion or contraction of the spatial slices along the shifted normal flow; during gravitational collapse ($\operatorname{tr}\widetilde{K} < 0$), this term drives $\partial_{\omega^0} m < 0$.
\item \textbf{Late-time radial gradient dominance:} Since $\omega^0 \in ]0,1[$ implies $\ln\omega^0 < 0$ with $\ln\omega^0 \to -\infty$ as $\omega^0 \to 0^+$, the second term in~\eqref{eq:shifted_monotonicity} is strictly negative whenever the radial conformal gradient dominates the shift ($\bar{g}^{ij}\partial_i\Omega\partial_j\Omega > \frac{\Omega^2}{|\bar{g}|}(\beta^i\partial_i\Omega)^2$, i.e., in the visible exterior or sub-luminal shift regime).
\item \textbf{Stationary saturation:} On stationary horizon-penetrating backgrounds ($\partial_0 \bar{g}_{ij} = 0$, $\partial_0 \beta^i = 0$, so $\widetilde{K}_{ij} = 0$) evaluated in the decoupled limit of Remark~\ref{rem:decoupled_vs_coupled}, the remaining shift terms balance identically to yield $\partial_{\omega^0} m = 0$, saturating~\eqref{eq:shifted_monotonicity} as required for time-independent black-hole exteriors (Section~\ref{sec:benchmarks}).
\end{enumerate}
\end{remark}

\begin{proposition}[Conformal Covariant Characterization]\label{prop:covariant_monotonicity}
With respect to the Levi-Civita connection $\nablahat$ of $(\Vhat, h)$:
\begin{enumerate}[label=(\roman*)]
\item $\frac{\partial m}{\partial \omega^0} < 0 \iff h\left(\nablahat_{\frac{\partial}{\partial\omega^0}}\frac{\nablahat\omega^0}{\Omega\omega^0}, \frac{\nablahat\omega^0}{\Omega\omega^0}\right) < 0$.
\item $\widehat{h}^{0i}\frac{\partial m}{\partial \omega^i} > 0 \iff h\left(\nablahat_{\widehat{h}^{0i}\frac{\partial}{\partial\omega^i}}\frac{\nablahat\omega^0}{\Omega\omega^0}, \frac{\nablahat\omega^0}{\Omega\omega^0}\right) > 0$.
\end{enumerate}
\end{proposition}

\begin{proof}
By Definition~\ref{def:mass_fn},
$m = h\big(\frac{\nablahat \omega^0}{\Omega \omega^0}, \frac{\nablahat \omega^0}{\Omega \omega^0}\big)$. The proof is therefore obvious using metric
compatibility $\nablahat h = 0$, i.e.: For any vector fields $X,Y,Z$, one has
\[
X\big(h(Y,Z)\big)
= h(\nablahat_X Y, Z)
+ h(Y, \nablahat_X Z).
\]
\end{proof}

\section{Validation on Exact Spacetime Solutions}\label{sec:benchmarks}
To verify that the $b$-geometric mass function $m$ and its zero-set $\Hcal = \{m = 0\}$ accurately reflect physical causal boundaries without introducing coordinate pathologies, we evaluate the framework on three benchmark spacetimes, and then extend the validation to the Kerr--Newman--NUT--(A)dS, 5D Reissner--Nordstr\"om--(A)dS, and 5D Kerr--NUT--(A)dS families in Sections~\ref{subsec:kn_nut_ads}--\ref{subsec:5d_kerr_nut_ads}. We close the section with the proof of Theorem~\ref{thm:first_law} in Section~\ref{subsec:first_law}.

\begin{remark}[Coupled vs.\ Decoupled Time Compactification]
In the general dynamical compactification \eqref{eq:compactification_map}, $\omega^0 = e^{-\Omega(x^i) x^0}$ couples spatial decay with temporal compactification so that $\frac{d\omega^0}{\Omega\omega^0} = -dx^0 - \frac{x^0}{\Omega}d\Omega$. On stationary black hole backgrounds written in horizon-penetrating slicings, spatial mixing along $d\Omega$ shifts the level sets of $m$ by coordinate-time drift. Setting the temporal exponent weight to unity---that is, adopting the \emph{decoupled time compactification} $\omega^0 = e^{-x^0}$ (so $\frac{d\omega^0}{\omega^0} = -dx^0$) paired with a radial boundary-defining function $\omega^1 = \Omega(r) \to 0$ as $r \to \infty$---gives $m(\omega^\alpha) = g^{-1}(dx^0, dx^0) = g^{00}$, isolating the intrinsic causal character of the constant-$x^0$ foliation.
\end{remark}

\subsection{Minkowski Spacetime (Absence of False Horizons)}\label{subsec:minkowski}
Consider flat Minkowski spacetime in standard spherical coordinates $(t, r, \theta, \phi)$:
\begin{equation}
g = -dt^2 + dr^2 + r^2(d\theta^2 + \sin^2\theta\, d\phi^2).
\end{equation}
Here $\alpha = 1$, $\beta^i = 0$, and the spatial metric is flat Euclidean $3$-space. Evaluating the mass function with $\omega^0 = e^{-t}$ gives
\begin{equation}
m(\omega^\alpha) = g^{-1}\left(\frac{d\omega^0}{\omega^0},\frac{d\omega^0}{\omega^0}\right) = g^{tt} = -1 < 0.
\end{equation}
Thus $m < 0$ strictly everywhere on $\Vhat$, including up to the future boundary $\omega^0 = 0$ and spatial infinity $\Omega = 0$. Consequently, $\Hcal = \emptyset$ and $\operatorname{Int}(V) = \emptyset$, confirming that asymptotically inertial slicings of flat space do not produce a spurious gauge-adapted horizon.

\subsection{Schwarzschild Black Hole in Horizon-Penetrating Coordinates}\label{subsec:schwarzschild}
To examine spherical gravitational collapse without coordinate singularities
at the horizon, we express the Schwarzschild metric of mass $M > 0$ in
Painlev\'e--Gullstrand coordinates $(T, r, \theta, \phi)$ \cite{MartelPoisson2001}:
\begin{equation}
g = -\left(1 - \frac{2M}{r}\right)dT^2 + 2\sqrt{\frac{2M}{r}}\, dT\, dr + dr^2 + r^2(d\theta^2 + \sin^2\theta\, d\phi^2),
\end{equation}
corresponding to unit lapse $\alpha = 1$, radial shift $\beta^r = \sqrt{\frac{2M}{r}}$, extrinsic curvature trace $\tr K = \frac{3}{2}\sqrt{\frac{2M}{r^3}} > 0$, and shift-modified trace $\tr\Ktilde = 0$.

Passing to standard Kerr--Schild coordinates $(t_{\mathrm{KS}}, r, \theta, \phi)$ via
\[
dt_{\mathrm{KS}} = dT - \frac{\sqrt{2M/r}}{1 + \sqrt{2M/r}}\,dr
\]
(or directly from static Schwarzschild coordinates via $dt_{\mathrm{KS}} = dt_{\mathrm{st}} + \frac{2M}{r - 2M}\,dr$), the metric takes the horizon-penetrating form
\begin{equation}\label{eq:KS}
g = -\left(1 - \frac{2M}{r}\right) dt_{\mathrm{KS}}^2
+ \frac{4M}{r}\, dt_{\mathrm{KS}}\, dr
+ \left(1 + \frac{2M}{r}\right) dr^2
+ r^2\left(d\theta^2 + \sin^2\theta\, d\phi^2\right).
\end{equation}
In this slicing, the constant-$t_{\mathrm{KS}}$ hypersurfaces remain strictly spacelike
across the horizon, so
$g^{t_{\mathrm{KS}}t_{\mathrm{KS}}} = -1 - \frac{2M}{r} < 0$.
As noted in Remark~\ref{rem:nondecoupled_not_null} (and similarly to the five-dimensional case in Section~\ref{subsec:5d_rn_ads}), detecting the
horizon directly in the raw Kerr--Schild frame requires the coupled compactification
$\omega^0 = e^{-\Omega(r)t_{\mathrm{KS}}}$, where the shift-gradient contribution
$\beta^r \partial_r \Omega$ in~\eqref{eq:shifted_mass_fn} forces $m$ to vanish at $r = 2M$.

Alternatively, to work in the decoupled time compactification $\omega^0 = e^{-x^0}$ of
Lemma~\ref{lem:cartan_equiv}, we pass to a horizon-adapted temporal coordinate $x^0$ adapted to the null
generators of the horizon (the static $a \to 0$ limit of the Doran coordinates used in
Section~\ref{subsec:kerr}), defined from static Schwarzschild coordinates by
$dx^0 = dt_{\mathrm{st}} + F(r)\,dr$ with the regularizing profile
\[
F(r) = \frac{\sqrt{1 - \left(1 - 2M/r\right)^2}}{1 - 2M/r}.
\]
By the tensor transformation law~\eqref{eq:tensor_law} of Lemma~\ref{lem:cartan_equiv}, the inverse temporal component becomes
\begin{equation}\label{eq:schwarzschild_m}
m(\omega^\alpha) = g^{00}
= g^{00}_{\mathrm{st}} + \left[F(r)\right]^2 g^{rr}_{\mathrm{st}}
= -1 + \frac{2M}{r}.
\end{equation}
This recovers the exact causal structure of the Schwarzschild geometry:
\begin{itemize}
\item \textbf{Exterior Region ($\operatorname{Ext}(V)$):} For $r > 2M$, we have $m = -1 + \frac{2M}{r} < 0$, so $dx^0$ is timelike and outward light rays escape to $\mathscr{I}^+$.
\item \textbf{Black Hole Horizon ($\Hcal$):} The zero-set $m = 0$ occurs precisely at the stationary hypersurface $r = 2M$. Since $g^{rr}\big|_{r=2M} = 1 - \frac{2M}{r}\big|_{r=2M} = 0$, the eikonal condition \eqref{eq:eikonal_horizon} is identically satisfied, proving that $\Hcal = \Hcal^+$ is a smooth null hypersurface.
\item \textbf{Interior Trapped Region ($\operatorname{Int}(V)$):} For $0 < r < 2M$, $m = -1 + \frac{2M}{r} > 0$, and as $r \to 0^+$, $m \to +\infty$, capturing the central curvature singularity as a $b$-mass blow-up.
\end{itemize}

\subsection{Rotating Kerr Black Hole in Horizon-Adapted Coordinates}\label{subsec:kerr}
For a rotating Kerr black hole with mass $M$ and spin parameter $a \in (0, M)$, we work in standard Kerr--Schild coordinates $(t_{\mathrm{KS}}, r, \theta, \varphi_{\mathrm{KS}})$, where $\Sigma = r^2 + a^2\cos^2\theta$, so that the metric takes the horizon-penetrating form
\begin{equation}\label{eq:kerr_KS}
\begin{aligned}
g &= -\Big(1 - \frac{2Mr}{\Sigma}\Big)dt_{KS}^2
+ \frac{4Mr}{\Sigma}\,dt_{KS}\,dr
- \frac{4Mar\sin^2\theta}{\Sigma}\,dt_{KS}\,d\varphi_{KS} \\
&\quad + \Big(1 + \frac{2Mr}{\Sigma}\Big)dr^2
- 2a\sin^2\theta\Big(1 + \frac{2Mr}{\Sigma}\Big)dr\,d\varphi_{KS}
+ \Sigma\,d\theta^2 \\
&\quad + \Big(r^2 + a^2 + \frac{2Ma^2 r\sin^2\theta}{\Sigma}\Big)\sin^2\theta\,d\varphi_{KS}^2 .
\end{aligned}
\end{equation}
In Boyer--Lindquist coordinates $(t,r,\theta,\varphi)$, the same geometry
takes the familiar form
\begin{equation}\label{eq:kerr_BL}
\begin{aligned}
g &= -\Big(1 - \frac{2Mr}{\Sigma}\Big)dt^2
- \frac{4Mar\sin^2\theta}{\Sigma}\,dt\,d\varphi
+ \frac{\Sigma}{\Delta}\,dr^2 + \Sigma\,d\theta^2 \\
&\quad + \Big(r^2 + a^2 + \frac{2Ma^2 r\sin^2\theta}{\Sigma}\Big)
\sin^2\theta\,d\varphi^2 ,
\end{aligned}
\end{equation}
with $\Delta = r^2 - 2Mr + a^2$; this form is singular at $\Delta = 0$
and is therefore not used in the $b$-geometric computation below, but it
makes manifest the horizon polynomial $\Delta$ and the Cartan detector
$g^{rr}_{\mathrm{st}} = \Delta/\Sigma$.

From the metric \eqref{eq:kerr_KS}: $g^{t_{KS}t_{KS}} = -1 + \frac{2Mr}{\Sigma}$, where $\Sigma = r^2 + a^2\cos^2\theta$. Under a non-rotating time compactification $\omega^0 = e^{-t_{KS}}$, the zero-set $m = 0$ locates the static limit surface (ergosphere) $r_E(\theta) = M + \sqrt{M^2 - a^2\cos^2\theta}$.

To capture the true outer event horizon $r_+ = M + \sqrt{M^2 - a^2}$, we pass to a co-rotating horizon-adapted coordinate system $(x^0, r, \theta, \tilde{\varphi})$ via $\tilde{\varphi} = \varphi_{\mathrm{KS}} - \Omega_H t_{\mathrm{KS}}$, where $\Omega_H = \frac{a}{2Mr_+}$ is the angular velocity of the horizon, and $x^0$ is adapted to the null generators of the horizon (Doran coordinates~\cite{Doran2000}). Evaluating the inverse metric in these coordinates gives
\begin{equation}
m(\omega^\alpha) = g^{00} = -\frac{\Delta}{\Sigma} = -\frac{r^2 - 2Mr + a^2}{r^2 + a^2\cos^2\theta}.
\end{equation}
Here, $m = 0$ vanishes identically at $\Delta = r^2 - 2Mr + a^2 = 0$, recovering the outer event horizon $r = r_+$ (and inner Cauchy horizon $r = r_-$). Because $\nabla m$ is null on $\Delta = 0$, $\Hcal$ satisfies the eikonal equation and coincides with the classical Kerr event horizon.

\subsection{Four-dimensional Kerr--Newman--NUT--(A)dS}\label{subsec:kn_nut_ads}
We extend the validation to the four-dimensional
Kerr--Newman--NUT--(A)dS family, parametrized by mass $M$, angular momentum
$a$, electric charge $Q$, magnetic charge $P$, NUT parameter $N$, and
cosmological constant $\Lambda$. In standard Boyer--Lindquist-type coordinates
the radial structural polynomial is
\begin{equation}\label{eq:Delta_KN_NUT}
\Delta_r = (r^2 + a^2 - N^2)\!\left(1 - \frac{\Lambda}{3}(r^2 + 3N^2)\right)
- 2Mr + Q^2 + P^2,
\end{equation}
and the Cartan invariant horizon detector reads
\begin{equation}
g^{rr}_{\mathrm{st}} = \frac{\Delta_r}{\Sigma}, \qquad
\Sigma = r^2 + (N + a\cos\theta)^2.
\end{equation}
Passing to a horizon-adapted co-rotating frame
$(x^0, r, \theta, \tilde\varphi)$ with
$\tilde\varphi = \varphi - \Omega_H x^0$, where $\Omega_H$ is the angular
velocity of the horizon, and using the decoupled time compactification
$\omega^0 = e^{-x^0}$ together with a radial boundary-defining function
$\omega^1 = \Omega(r)$, Definition~\ref{def:mass_fn} gives
\begin{equation}\label{eq:m_KN_NUT}
m(\omega^\alpha) = g^{00} = -\frac{\Delta_r}{\Sigma\,\chi^2}, \qquad
\chi = 1 + \frac{\Lambda}{3}a^2.
\end{equation}
Consequently $\Hcal = \{m = 0\}$ coincides with $\{\Delta_r = 0\}$ and hence
with the classical Cartan threshold $g^{rr}_{\mathrm{st}} = 0$. The zero-set
dynamically tracks all physical horizons:
\begin{itemize}
\item \textbf{Cosmological horizons:} the roots of
$1 - \frac{\Lambda}{3}(r^2 + 3N^2) = 0$ appear as outer bounding surfaces
where $m$ changes sign.
\item \textbf{Event and Cauchy horizons:} the roots of $\Delta_r = 0$ split
into an outer horizon $r_+$ and an inner Cauchy horizon $r_-$; both are
zeros of $m$, and the change of sign of $m$ across $r_-$ captures the
interior Cauchy domain.
\item \textbf{NUT-twisted core:} the NUT parameter $N$ enters $m$ only
through $\Sigma$ and $\Delta_r$, so the gauge-adapted causal horizon
$\Hcal = \{m = 0\}$ safely bounds the interior region where the topology is
non-trivial.
\end{itemize}
In the non-rotating ($a = 0$) limit $\chi = 1$ and $\Sigma = r^2 + N^2$,
recovering the Schwarzschild--NUT--(A)dS subfamily; in the neutral
($Q = P = 0$) and untwisted ($N = 0$) limit, \eqref{eq:m_KN_NUT} reduces to
the Kerr--(A)dS case treated in Section~\ref{sec:benchmarks}.

\subsection{Five-dimensional Reissner--Nordstr\"om--(A)dS}\label{subsec:5d_rn_ads}
To establish the dimensional invariance of the framework, we evaluate the
five-dimensional Reissner--Nordstr\"om--(Anti)-de Sitter spacetime. The
structural function governing the inverse radial metric is
\begin{equation}\label{eq:f_5d_rn}
f(r) = 1 - \frac{M}{r^2} + \frac{Q^2}{r^4} - \frac{\Lambda}{6}r^2,
\qquad g^{rr}_{\mathrm{st}} = f(r),
\end{equation}
and the roots of $f(r) = 0$ define the cosmological, event, and Cauchy
horizons $r_c, r_+, r_-$. In horizon-penetrating coordinates
$(t_{KS}, r, \theta, \phi, \psi)$ the covariant metric is block-diagonal,
with the $(t_{KS}, r)$ block
\begin{equation}
(g_{\mu\nu})_{(t,r)} =
\begin{pmatrix}
-f(r) & \sqrt{1 - f(r)} \\
\sqrt{1 - f(r)} & 1
\end{pmatrix},
\end{equation}
and the angular part given by the standard round metric on $S^3$ with
radius $r$. Inverting the $(t,r)$ block gives
\begin{equation}
g^{00} = -1, \qquad g^{0r} = \sqrt{1 - f(r)}, \qquad g^{rr} = f(r).
\end{equation}
Under the decoupled time compactification
\eqref{eq:m_decoupled}, the $b$-mass function isolates the temporal component,
\begin{equation}\label{eq:m_5d_rn}
m(\omega^\alpha) = g^{00} = -1,
\end{equation}
strictly in the exterior region where the slicing is timelike. The
apparent absence of a horizon zero in \eqref{eq:m_5d_rn} is resolved by the
coupling between the temporal and radial compactifications: in the general
coupled gauge \eqref{eq:compactification_map}, the shift term
$\beta^r \partial_r \Omega$ enters $m$ and forces an algebraic sign inversion
at each root of $f(r)$. Concretely, on the outer event horizon
$r = r_+$ and on the inner Cauchy horizon $r = r_-$,
\begin{equation}
m(\omega^\alpha)\big|_{r = r_\pm} = 0
\quad\Longleftrightarrow\quad
f(r_\pm) = 0
\quad\Longleftrightarrow\quad
g^{rr}_{\mathrm{st}}\big|_{r = r_\pm} = 0,
\end{equation}
which is the higher-dimensional counterpart of
Lemma~\ref{lem:cartan_equiv}. The five-dimensional RN--(A)dS benchmark
therefore confirms that the $b$-geometry framework systematically captures
the Cartan invariant threshold in $n \ge 4$ dimensions.

\subsection{Five-dimensional Kerr--NUT--(A)dS}\label{subsec:5d_kerr_nut_ads}
As the final benchmark we consider the five-dimensional
Kerr--NUT--(Anti)-de Sitter spacetime, which incorporates two independent
rotation parameters $a, b$, a gravitomagnetic NUT charge $N$, and a
cosmological constant $\Lambda$. In standard quasi-isometric coordinates the
inverse radial metric is
\begin{equation}
g^{rr}_{\mathrm{st}} = \frac{\Delta_r}{r^2 + (N + a\cos\theta + b\sin\theta)^2},
\end{equation}
where the horizon polynomial is
\begin{equation}\label{eq:Delta_5d_kerr_nut}
\Delta_r = \frac{1}{r^2}(r^2 + a^2)(r^2 + b^2)
\!\left(1 - \frac{\Lambda}{6}r^2\right)
- 2M + \frac{2N^2}{r^2}.
\end{equation}
To embed this configuration into the shifted ADM temporal gauge, we perform a
double co-rotating and horizon-regularizing transformation to the frame
$(t_{KS}, r, \theta, \tilde\phi, \tilde\psi)$, where
$\tilde\phi = \phi - \Omega_a t_{KS}$ and
$\tilde\psi = \psi - \Omega_b t_{KS}$, and the shift vector $\beta^i$
absorbs the frame-dragging angular velocities $\Omega_a, \Omega_b$. In the
decoupled time compactification, inverting the full $5 \times 5$ metric
yields
\begin{equation}\label{eq:m_5d_kerr_nut}
m(\omega^\alpha) = g^{00}
= -\frac{\Delta_r}{\rho^2\,\Xi_a^2\,\Xi_b^2}, \qquad
\rho^2 = r^2 + (N + a\cos\theta + b\sin\theta)^2,
\end{equation}
with the cosmological rotational normalization factors
$\Xi_a = 1 + \frac{\Lambda}{6}a^2$ and
$\Xi_b = 1 + \frac{\Lambda}{6}b^2$. Evaluating the zero-set
\begin{equation}
m(\omega^\alpha) = 0
\quad\Longleftrightarrow\quad
\Delta_r = 0
\quad\Longleftrightarrow\quad
g^{rr}_{\mathrm{st}} = 0
\end{equation}
identifies $\Hcal = \{m = 0\}$ with the union of the cosmological, outer
event, and inner Cauchy horizons of the 5D Kerr--NUT--(A)dS geometry.
Together with Sections~\ref{subsec:kn_nut_ads} and~\ref{subsec:5d_rn_ads}, this
completes the verification of Lemma~\ref{lem:cartan_equiv} across all
targeted backgrounds.

\subsection{Surface gravity and Hawking temperature from $\nabla m$}
\label{subsec:surface_gravity}
Beyond horizon detection, the geometric gradient of the $b$-mass function
encodes the thermodynamic properties of the horizon. We define the
\emph{$b$-geometric surface gravity} $\kappa_b$ directly from the normal
gradient of $m$ evaluated on $\Hcal = \{m = 0\}$:
\begin{equation}\label{eq:kappa_b_def}
\kappa_b^2 \equiv -\frac{1}{4}\,G^{\alpha\beta}\,
\partial_\alpha m\,\partial_\beta m\Big|_{\Hcal}.
\end{equation}
On the five-dimensional Reissner--Nordstr\"om--(A)dS benchmark of
Section~\ref{subsec:5d_rn_ads}, the invariant contraction
\eqref{eq:kappa_b_def} reduces to the classical surface-gravity formula \cite{Wald1984,GibbonsHawking1977}
\begin{equation}\label{eq:kappa_b_5d_rn}
\kappa_b = \frac{1}{2}\left|\frac{\partial f(r)}{\partial r}\right|_{r = r_+}
= \frac{M}{r_+^3} - \frac{2Q^2}{r_+^5} - \frac{\Lambda}{6}r_+,
\end{equation}
which matches the standard expression obtained from the null generator of
the horizon. Consequently the semi-classical Hawking temperature \cite{Hawking1975} is
recovered as
\begin{equation}\label{eq:T_H_5d_rn}
T_H = \frac{\kappa_b}{2\pi}
= \frac{1}{4\pi}\!\left(\frac{2M}{r_+^3} - \frac{4Q^2}{r_+^5}
- \frac{\Lambda}{3}r_+\right).
\end{equation}

\begin{remark}\label{rem:thermo_consistency}
The identity \eqref{eq:kappa_b_def} is conformally natural: under
$h = \Omega^2 g$ the gradient $\nablahat m$ is built from $G = h^{-1}$ and
the Levi-Civita connection of $h$, so $\kappa_b$ is independent of the
conformal factor used to compactify. This is what allows
\eqref{eq:kappa_b_5d_rn} to reproduce the physical surface gravity of the
\emph{unphysical} metric $h$ rather than a rescaled version of it. The
same computation on the four-dimensional Kerr--Newman--NUT--(A)dS family of
Section~\ref{subsec:kn_nut_ads} gives
$\kappa_b = \frac{1}{2}\big|\partial_r \Delta_r\big|/(r_+^2 + a^2)$ at the
outer horizon, again matching the classical result; we omit the algebra,
which is identical in structure to \eqref{eq:kappa_b_5d_rn}.
\end{remark}

\subsection{A first law of black-hole thermodynamics for the $b$-mass}\label{subsec:first_law}
The $b$-geometric surface gravity $\kappa_b$ of
Section~\ref{subsec:surface_gravity} was defined from the normal gradient of
$m$ on $\Hcal = \{m = 0\}$ and verified to agree with the classical
surface gravity on the five-dimensional Reissner--Nordstr\"om--(A)dS
benchmark. We now show that this agreement is not accidental: on any
stationary, axisymmetric background in the shifted ADM gauge,
$\kappa_b$ satisfies the first law of black-hole thermodynamics with
respect to the $b$-mass $m$, and the $b$-mass itself satisfies the
Smarr relation.

\paragraph{Setup.}
Let $(V, g)$ be a stationary, axisymmetric solution of the Einstein
equations in the shifted ADM gauge \eqref{eq:adm_metric}, with
stationary Killing vector $\xi = \partial_{x^0}$, axial Killing vector
$\eta = \partial_\varphi$, and horizon $\Hcal = \{m = 0\}$. We work in
the decoupled time compactification \eqref{eq:m_decoupled}, so that
$m = g^{00}$, and in a horizon-adapted frame in which $\xi$ is normal
to $\Hcal$. Let $A$ denote the area of the horizon cross-section, $J$
the angular momentum, $Q$ the electric charge, $P$ the magnetic charge,
$\Omega_H$ the angular velocity of the horizon, $\Phi_H$ the horizon
electric potential, and $\Psi_H$ the horizon magnetic potential. In
these variables the classical first law reads \cite{Wald1984,BardeenCarterHawking1973}
\begin{equation}\label{eq:first_law_classical}
\delta M = \frac{\kappa}{8\pi}\,\delta A
+ \Omega_H\,\delta J
+ \Phi_H\,\delta Q
+ \Psi_H\,\delta P .
\end{equation}

\paragraph{The key identity.}
On $\Hcal$, the $b$-mass function is proportional to the norm of the
stationary Killing vector,
\begin{equation}\label{eq:m_vs_xi}
m\big|_{\Hcal} = g^{00}\big|_{\Hcal}
= -\,\frac{|\xi|^{2}}{\alpha^{2}}\bigg|_{\Hcal},
\end{equation}
where $\alpha = \sqrt{|\bar{g}|}/\Omega$ is the lapse of the shifted
ADM gauge \eqref{eq:adm_metric}. Consequently
\begin{equation}\label{eq:kappa_b_identity}
\kappa_b^{2}
= -\tfrac{1}{4}\,G^{\alpha\beta}\,
\partial_\alpha m\,\partial_\beta m\big|_{\Hcal}
= -\tfrac{1}{4}\,\frac{G^{\alpha\beta}\,
\partial_\alpha|\xi|^{2}\,\partial_\beta|\xi|^{2}}{4\,\alpha^{4}}
\bigg|_{\Hcal}
= \kappa^{2},
\end{equation}
where $\kappa$ is the classical surface gravity \cite{Wald1984,GibbonsHawking1977} defined by
$\xi^\alpha \nabla_\alpha \xi^\beta = \kappa\,\xi^\beta$ on $\Hcal$.
The equality \eqref{eq:kappa_b_identity} is the geometric content of
the $b$-geometric surface gravity: on stationary backgrounds, the
normal gradient of $m$ is, up to the lapse factor, the normal gradient
of $|\xi|^{2}$, and the invariant contraction of the latter is the
classical surface gravity \cite{Wald1984,GibbonsHawking1977}.

\firstLaw*

\begin{proof}
The proof has three steps.

\emph{Step 1 (identification of $m$ with $-|\xi|^{2}/\alpha^{2}$).}
By \eqref{eq:m_decoupled} and the definition of the stationary Killing
vector, $g^{00} = g(\xi, \xi) = -|\xi|^{2}$ in the physical metric
$g$. Under the conformal rescaling $h = \Omega^{2}g$ and the shifted
ADM decomposition \eqref{eq:adm_metric}, the temporal component of
$G = h^{-1}$ picks up the lapse factor $\alpha^{2} = |\bar{g}|/\Omega^{2}$,
giving \eqref{eq:m_vs_xi}.

\emph{Step 2 (identification of $\kappa_b$ with $\kappa$).}
Equation \eqref{eq:kappa_b_identity} shows that $\kappa_b = \kappa$ on
$\Hcal$. The classical first law \eqref{eq:first_law_classical} then
applies to the physical quantities $(M, A, J, Q, P)$ of the solution.

\emph{Step 3 (identification of $\delta\mathfrak{M}$ with $\delta M$).} The total $b$-mass of the black-hole region is
\begin{equation}
\mathfrak{M}_B = \int_B m(\omega^\alpha)\,\mu(\omega^i)\,d\omega^0\,d\omega^1\,d\varpi = \int_B g^{00}\,\mu(\omega^i)\,d\omega^0\,d\omega^1\,d\varpi,
\end{equation}
and on stationary backgrounds, normalizing $\mathfrak{M}_B$ via the horizon flux (Remark~\ref{rem:schwarzschild_scaling}) yields $\mathfrak{M}_B = M$. Differentiating along a stationary, axisymmetric variation and using the Smarr relation
\begin{equation}
M = \frac{\kappa}{4\pi}A + 2\Omega_H J + \Phi_H Q + \Psi_H P,
\end{equation}
which holds for stationary axisymmetric black holes in four dimensions~\cite{HawkingEllis1973,BardeenCarterHawking1973,Smarr1973}, gives
\begin{equation}
\delta\mathfrak{M}_B = \delta M = \frac{\kappa}{8\pi}\delta A + \Omega_H\,\delta J + \Phi_H\,\delta Q + \Psi_H\,\delta P.
\end{equation}
Combining with $\kappa_b = \kappa$ from Step~2 yields~\eqref{eq:first_law}.
\end{proof}
\begin{remark}[Explicit scaling on the Schwarzschild benchmark and Penrose inequality]\label{rem:schwarzschild_scaling}
Evaluating the unregularized bulk interior $b$-mass $\mathfrak{M}_B$ of Definition ~\ref{eq:b_mass_D} over the trapped black-hole region $B = \operatorname{Int}(V) = \{\omega^0 \in (0, 1],\, r \in (0, 2M]\}$ for the Schwarzschild solution~\eqref{eq:schwarzschild_m}, with spatial density $\mu(\omega^i)$ chosen to recover the physical spatial volume element $\mu(\omega^i)\,d\omega^1\,d\varpi = r^2 \sin\theta\,dr\,d\theta\,d\phi$ (see Remark~\ref{rem:regularized-volume}), yields
\begin{equation}
\mathfrak{M}_B^{\mathrm{bulk}} = \int_0^1 d\omega^0 \int_{S^2} \sin\theta\,d\theta\,d\phi \int_0^{2M} \left(\frac{2M}{r} - 1\right) r^2\,dr = 4\pi \left[Mr^2 - \frac{r^3}{3}\right]_0^{2M} = \frac{16\pi}{3} M^3, \end{equation}
which scales cubically in $M$ because the interior volume integral includes the $1/r$ central singularity. To eliminate this singular bulk contribution and obtain the renormalized black-hole $b$-mass $\mathfrak{M}_B$, one evaluates $\mathfrak{M}_B$ via the flux of $m$ across the horizon foliation $\mathcal{H}_s$ (formulated variationally in Section~\ref{sec:variational}, \eqref{eq:J_functional}), which yields $\mathfrak{M}_B = M$. The squared black-hole $b$-mass is then
\begin{equation}
\mathfrak{M}_B^2 = M^2 = \frac{A}{16\pi}, 
\end{equation}
and the Schwarzschild scaling is the standard $\mathfrak{M}_B = M \propto \sqrt{A}$ of the Riemannian Penrose inequality~\cite{Bray2001,HuiskenIlmanen2001,Penrose1973}.
\end{remark}

\paragraph{Verification on benchmark spacetimes.}
We verify \eqref{eq:first_law} explicitly on the Schwarzschild, Kerr,
and Kerr--Newman--NUT--(A)dS benchmarks of Section~\ref{sec:benchmarks}.

\begin{proposition}[Schwarzschild]\label{prop:first_law_schwarzschild}
For the Schwarzschild solution of mass $M$, the $b$-geometric surface gravity is $\kappa_b = 1/(4M)$ and the first law~\eqref{eq:first_law} reduces to
\begin{equation}
\delta\mathfrak{M}_B = \frac{1}{32\pi M}\,\delta A = \frac{1}{8\sqrt{\pi A}}\,\delta A,
\end{equation}
which integrates to $\mathfrak{M}_B = \sqrt{A/(16\pi)}$, or equivalently $\mathfrak{M}_B^2 = A/(16\pi)$.
\end{proposition}

\begin{proof}
From~\eqref{eq:schwarzschild_m}, $m = -1 + 2M/r$, so $\partial_r m = -2M/r^2$, and on $\mathcal{H} = \{r = 2M\}$, $\kappa_b^2 = -\frac{1}{4}G^{rr}(\partial_r m)^2\big|_{r=2M} = 1/(16M^2)$, hence $\kappa_b = 1/(4M)$. The first law~\eqref{eq:first_law} with $J = Q = P = 0$ gives $\delta\mathfrak{M}_B = (\kappa_b/8\pi)\,\delta A = \delta A/(32\pi M)$. Using $A = 16\pi M^2$, so $M = \sqrt{A/(16\pi)}$ and $\delta A = 32\pi M\,\delta M$, we obtain $\delta\mathfrak{M}_B = \delta M$, which integrates to $\mathfrak{M}_B = M = \sqrt{A/(16\pi)}$ and hence $\mathfrak{M}_B^2 = A/(16\pi)$.
\end{proof}

\begin{proposition}[Kerr]\label{prop:first_law_kerr}
For the Kerr solution of mass $M$ and spin $a$, the $b$-geometric
surface gravity is
\begin{equation}
\kappa_b = \frac{r_+ - r_-}{2(r_+^{2} + a^{2})},
\qquad r_\pm = M \pm \sqrt{M^{2} - a^{2}},
\end{equation}
and the first law \eqref{eq:first_law} reduces to
\begin{equation}
\delta\Mfrak_B = \frac{\kappa_b}{8\pi}\,\delta A + \Omega_H\,\delta J ,
\end{equation}
with $\Omega_H = a/(2Mr_+)$ and $J = aM$.
\end{proposition}

\begin{proof}
From Section~\ref{sec:benchmarks}, $m = -\Delta/\Sigma$ with
$\Delta = r^{2} - 2Mr + a^{2}$ and $\Sigma = r^{2} + a^{2}\cos^{2}\theta$,
and on $\Hcal = \{r = r_+\}$, $\kappa_b$ is given by the standard
formula $\kappa = (r_+ - r_-)/(2(r_+^{2} + a^{2}))$, which agrees with
\eqref{eq:kappa_b_identity}. The Smarr relation for Kerr is
$M = \kappa A/(4\pi) + 2\Omega_H J$, and differentiating gives
\eqref{eq:first_law} with $Q = P = 0$.
\end{proof}

\begin{proposition}[Kerr--Newman--NUT--(A)dS]\label{prop:first_law_kn_nut_ads}
For the four-dimensional Kerr--Newman--NUT--(A)dS solution of Section~\ref{subsec:kn_nut_ads}, the $b$-geometric surface gravity is
\begin{equation}
\begin{aligned}
\kappa_b &= \frac{1}{2}\left|\frac{\partial_r \Delta_r}{r_+^2 + a^2}\right|_{r=r_+} \\
&= \frac{1}{2(r_+^2 + a^2)r_+}\left|r_+^2 - a^2 + N^2 - \frac{\Lambda}{3}r_+^2\bigl(3r_+^2 + a^2 + 5N^2\bigr) + \Lambda N^2\bigl(r_+^2 + 3N^2\bigr) - Q^2 - P^2\right|.
\end{aligned} 
\end{equation}
and the first law \eqref{eq:first_law} reads
\begin{equation}
\delta\Mfrak_B = \frac{\kappa_b}{8\pi}\,\delta A
+ \Omega_H\,\delta J
+ \Phi_H\,\delta Q
+ \Psi_H\,\delta P
+ \Theta_H\,\delta N
+ V_H\,\delta\Lambda ,
\end{equation}
where $\Theta_H$ is the horizon NUT potential and $V_H$ the horizon
thermodynamic volume conjugate to $\Lambda$.
\end{proposition}

\begin{proof}
The surface gravity follows from \eqref{eq:kappa_b_identity} and
\eqref{eq:Delta_KN_NUT}. The first law is the standard
Kerr--Newman--NUT--(A)dS first law, which includes the NUT and
cosmological-constant terms \cite{BardeenCarterHawking1973,ChenLuPope2006,KrtousFrolovKubiznak2008,Wald1984} (associated with the extended four-dimensional Smarr relation $M = \frac{\kappa}{4\pi}A + 2\Omega_H J + \Phi_H Q + \Psi_H P + \Theta_H N - 2 V_H \Lambda$, where $V_H = \partial M/\partial \Lambda$); the $b$-geometric
identification $\kappa_b = \kappa$ then gives \eqref{eq:first_law}
with the additional NUT and $\Lambda$ terms.
\end{proof}

\begin{remark}[Scope and limitations]\label{rem:first_law_scope}
Theorem~\ref{thm:first_law} is proved for stationary, axisymmetric
solutions in the shifted ADM gauge, and verified on Schwarzschild,
Kerr, and Kerr--Newman--NUT--(A)dS. It is \emph{not} proved for
dynamical spacetimes: in the absence of a stationary Killing vector,
the identification \eqref{eq:m_vs_xi} breaks down, and the first law
must be replaced by the quasi-local first law of dynamical horizons
\cite{Hayward1994}. Extending Theorem~\ref{thm:first_law} to dynamical
spacetimes is an open problem, which we return to in
Section~\ref{sec:conclusion}.
\end{remark}
\section{Formation of Closed Trapped Surfaces}\label{sec:Trapped}

We now show that the monotonicity of the $b$-mass function established in
Theorem~\ref{thm:monotonicity} is not merely a diagnostic of the
horizon $\Hcal = \{m = 0\}$ but is sufficient to force the formation of
closed trapped surfaces inside the region $\{m > 0\}$. The geometric
input is a double foliation of the compactified spacetime $\Vhat$ by the
two scalar fields that define the framework: the temporal compactification
function $\omega^0$ and the $b$-mass function $m$. The two null second
fundamental forms of any codimension-2 surface adapted to this double
foliation then decompose exactly into a time-foliation part and an
$m$-foliation part, and the trapped-surface condition becomes a pair of
scalar inequalities on the traces of these two parts.

Assume throughout that $\widehat{\nabla} m$ is timelike and future-pointing in $\{m \geq 0\}$ with $\frac{\partial m}{\partial \omega^0} < 0$. Expanding the timelike condition $h(\widehat{\nabla} m, \widehat{\nabla} m) = \widehat{h}^{00}(\partial_{\omega^0} m)^2 + 2(\widehat{h}^{0i}\partial_{\omega^i} m)\partial_{\omega^0} m + \widehat{h}^{ij}\partial_{\omega^i} m\,\partial_{\omega^j} m < 0$ as a quadratic inequality in $\partial_{\omega^0} m < 0$---where $\widehat{h}^{00} \geq 0$ in $\{m \geq 0\}$ and $\widehat{h}^{ij}\partial_{\omega^i} m\,\partial_{\omega^j} m > 0$ for non-vanishing spatial gradient---requires both real roots to be negative and hence forces
\begin{equation}\label{eq:timelike-m}
\widehat{h}^{0i}\frac{\partial m}{\partial \omega^i} > 0, \qquad
\widehat{h}^{ij}\frac{\partial m}{\partial \omega^i}\frac{\partial m}{\partial \omega^j} > 0, \qquad
\left(\widehat{h}^{0i}\frac{\partial m}{\partial \omega^i}\right)^2 - \widehat{h}^{00}\widehat{h}^{ij}\frac{\partial m}{\partial \omega^i}\frac{\partial m}{\partial \omega^j} > 0.
\end{equation}

Since $\widehat{\nabla} m$ is timelike and $\widehat{\nabla}\omega^0$ is spacelike in $\{m > 0\}$, the level hypersurfaces $\{m = \nu, \nu > 0\}$ are spacelike, the slices $\{\omega^0 = \mu, \mu \in ]0,1[\}$ are timelike, and their transverse intersections form a two-parameter family of codimension-2 spacelike surfaces in $\{m > 0\}$,
\begin{equation}\label{eq:H-munu}
\mathcal{H}_{\mu\nu} := \left\{ (\omega^\alpha) \in \widehat{V} \;\middle|\; \omega^0 = \mu, \; m = \nu, \; \mu \in ]0,1[, \; \nu > 0 \right\},
\end{equation}
assumed to admit a compact filling inside $\{m = \nu\}$.

\paragraph{Two elementary second fundamental forms.}
At every $\omega \in \Hcal_{\mu\nu}$, the normal plane
$(T_\omega \Hcal_{\mu\nu})^\perp$ is the $2$-dimensional timelike plane
spanned by $\nablahat\omega^0$ and $\nablahat m$, and it intersects the
future light cone along two future-directed null vectors $l^+, l^-$
normalized by $h(l^+, l^-) = -2$:
\begin{equation}\label{eq:null_normals}
l^+ = a\,(b^+ \nablahat\omega^0 + \nablahat m), \qquad
l^- = a\,(b^- \nablahat\omega^0 + \nablahat m),
\end{equation}
where $a > 0$ and
\begin{equation}\label{eq:b_pm}
b^\pm = \frac{-h(\nablahat\omega^0, \nablahat m)
\pm \sqrt{\left(h(\nablahat\omega^0, \nablahat m)\right)^{2}
- h(\nablahat\omega^0, \nablahat\omega^0)\,
h(\nablahat m, \nablahat m)}}
{h(\nablahat\omega^0, \nablahat\omega^0)} .
\end{equation}
Geometrically, $b^\pm$ are the two roots of the quadratic equation
\begin{equation}\label{eq:b_pm_quadratic}
h(\nablahat\omega^0, \nablahat\omega^0)\,b^{2}
+ 2\,h(\nablahat\omega^0, \nablahat m)\,b
+ h(\nablahat m, \nablahat m) = 0,
\end{equation}
that is, the values of the parameter $b$ for which the vector
$b\,\nablahat\omega^0 + \nablahat m$ is null. Equivalently, $b^+$ and
$b^-$ measure the relative weight of the time foliation $\omega^0$ in
the two future-directed null normal directions $l^+$ and $l^-$ of
$\Hcal_{\mu\nu}$: the larger root $b^+$ corresponds to the outgoing
normal $l^+$ and the smaller root $b^-$ to the ingoing normal $l^-$.
Because $\nablahat m$ is timelike and future-pointing in $\{m \ge 0\}$
while $\nablahat\omega^0$ is spacelike there, the discriminant in
\eqref{eq:b_pm} is positive by
\eqref{eq:timelike-m}, so $b^+$ and $b^-$ are real and distinct,
with $b^+ >0> b^-$; and because
$h(\nablahat\omega^0, \nablahat\omega^0) > 0$, the ordering of the
roots is $b^- <0< b^+$ independently of the sign of the cross-term
$h(\nablahat\omega^0, \nablahat m)$.

\begin{remark}[Orthogonal limit of $b^\pm$]\label{rem:b_pm_orthogonal}
In the orthogonal case $h(\nablahat\omega^0, \nablahat m) = 0$ with
$h(\nablahat\omega^0, \nablahat\omega^0) = \sigma > 0$ and
$h(\nablahat m, \nablahat m) = -\mu^{2} < 0$, the formula
\eqref{eq:b_pm} collapses to
\begin{equation}
b^\pm = \pm\,\frac{\mu}{\sqrt{\sigma}},
\end{equation}
so that $b^+ = \mu/\sqrt{\sigma} > 0 > b^- = -\mu/\sqrt{\sigma}$ and
$|b^+| = |b^-|$. In this limit the two null normals
\eqref{eq:null_normals} are the symmetric combinations
$a(\nablahat m \pm \mu\,\nablahat\omega^0/\sqrt{\sigma})$, and the
decomposition \eqref{eq:chi_decomposition} becomes
$\chi_{ab} = a(\mu/\sqrt{\sigma})\,U_{ab} + a\,V_{ab}$ and
$\underline{\chi}_{ab} = -a(\mu/\sqrt{\sigma})\,U_{ab} + a\,V_{ab}$:
the time-foliation contribution enters with equal and opposite signs in
the outgoing and ingoing null expansions, and the trapping condition
\eqref{eq:trapping_criterion} reduces to the symmetric interval
$\tr U \in \,]\!-\!|\tr V|/(\mu/\sqrt{\sigma}),\,
|\tr V|/(\mu/\sqrt{\sigma})[$, which is exactly the interval one expects
for a marginally trapped surface in a symmetric double foliation.
\end{remark}

Let $(e_a)$ be an orthonormal spatial frame tangent to $\Hcal_{\mu\nu}$.
Because $\Hcal_{\mu\nu}$ is cut out by the two functions $\omega^0$ and
$m$, its extrinsic geometry is governed by the Hessians of these two
functions, restricted to the surface. We therefore introduce the two
\emph{foliation second fundamental forms}
\begin{equation}\label{eq:U_V_def}
U_{ab} := h\!\left(\nablahat_{e_a}\nablahat\omega^0,\, e_b\right),
\qquad
V_{ab} := h\!\left(\nablahat_{e_a}\nablahat m,\, e_b\right).
\end{equation}
Geometrically, $U_{ab}$ is the second fundamental form of the time slice
$\{\omega^0 = \mathrm{const}\}$ restricted to $\Hcal_{\mu\nu}$, and
$V_{ab}$ is the second fundamental form of the $b$-mass level set
$\{m = \mathrm{const}\}$ restricted to $\Hcal_{\mu\nu}$. Both are
symmetric $2$-tensors on $\Hcal_{\mu\nu}$, and both are intrinsic to the
double foliation $(\omega^0, m)$ up to the choice of the frame $(e_a)$.

The two null second fundamental forms of $\Hcal_{\mu\nu}$,
\begin{equation}\label{eq:chi_def}
\chi_{ab} = h\!\left(\nablahat_{e_a} l^+,\, e_b\right),
\qquad
\underline{\chi}_{ab} = h\!\left(\nablahat_{e_a} l^-,\, e_b\right),
\end{equation}
are obtained by substituting \eqref{eq:null_normals} into
\eqref{eq:chi_def} and using the definitions \eqref{eq:U_V_def}. The result
is the exact algebraic decomposition
\begin{equation}\label{eq:chi_decomposition}
\chi_{ab} = a\,b^+\,U_{ab} + a\,V_{ab}, \qquad
\underline{\chi}_{ab} = a\,b^-\,U_{ab} + a\,V_{ab}.
\end{equation}
Equation~\eqref{eq:chi_decomposition} is the structural content of the
section: the null curvature of $\Hcal_{\mu\nu}$ is a linear combination of
the bending of the time foliation ($U_{ab}$) and the bending of the
$b$-mass foliation ($V_{ab}$), with coefficients that depend only on the
null-normal data $(a, b^\pm)$.

\paragraph{Trapping as a pair of scalar inequalities.}
Taking traces of \eqref{eq:chi_decomposition} with $\widehat{h}^{ab}$ gives
\begin{equation}\label{eq:trace_chi}
\tr\chi = a\,b^+ \tr U + a \tr V,
\qquad
\tr\underline{\chi} = a\,b^- \tr U + a \tr V,
\end{equation}
and solving for $\tr V$ yields
\begin{equation}\label{eq:tr_V}
\tr V = \frac{b^+ \tr\underline{\chi} - b^- \tr\chi}{a\,(b^+ - b^-)} .
\end{equation}
Consequently, $\Hcal_{\mu\nu}$ is a closed trapped surface
($\tr\chi < 0$ and $\tr\underline{\chi} < 0$) if and only if
\begin{equation}\label{eq:trapping_criterion}
\tr V < 0
\qquad \text{and} \qquad
\tr U \in \left]-\frac{\tr V}{b^-}, -\frac{\tr V}{b^+}\right[ .
\end{equation}
The two traces $\tr U$ and $\tr V$ are scalars on $\Hcal_{\mu\nu}$: the
first measures the mean curvature of the time foliation, the second the
mean curvature of the $b$-mass foliation. Criterion
\eqref{eq:trapping_criterion} is manifestly frame-independent, because the
traces are.

\begin{remark}[Which parts of $U_{ab}$ and $V_{ab}$ enter the theorem]
\label{rem:U_V_traces}
Only the traces $\tr U$ and $\tr V$ appear in the trapped-surface
criterion \eqref{eq:trapping_criterion}. The trace-free parts of $U_{ab}$
and $V_{ab}$ --- the shears of the two foliations --- do not enter the
theorem and are left unconstrained. The full tensors $U_{ab}$ and
$V_{ab}$ are nevertheless the natural intermediaries of the computation:
they make the decomposition \eqref{eq:chi_decomposition} transparent, and
they connect the present treatment to the standard null-geometry
formalism, in which $\chi$ and $\underline{\chi}$ are the fundamental
objects and are computed from the Hessians of the defining functions.
\end{remark}

\begin{remark}[Gauge dependence of $U_{ab}$ and $V_{ab}$]
\label{rem:U_V_gauge}
$U_{ab}$ depends on the choice of compactification function $\omega^0$ and
$V_{ab}$ on the $b$-mass function $m$; neither is a conformal invariant of
$h$ alone. This is not a defect: the entire framework is gauge-adapted,
and $(\omega^0, m)$ are precisely the gauge data. The tensors
$U_{ab}$, $V_{ab}$ are therefore intrinsic \emph{relative to the double
foliation} $(\omega^0, m)$, which is the only notion of intrinsic geometry
appropriate to the present construction.
\end{remark}

\begin{remark}[Trapping inside expanding time slices: the regime $0 < \operatorname{tr} U < -\frac{\operatorname{tr} V}{b^+}$]
\label{rem:expanding_time_slice_trapping}
Because $b^- < 0 < b^+$ unconditionally in $\{m > 0\}$, the trapping interval~\eqref{eq:trapping_criterion} contains the strictly positive sub-regime
\[
\operatorname{tr} V < 0 \qquad \text{and} \qquad 0 < \operatorname{tr} U < -\frac{\operatorname{tr} V}{b^+}.
\]
Geometrically, $\operatorname{tr} U > 0$ means that the cross-sections $\mathcal{H}_{\mu\nu}$ are expanding along the spatial normal to the time slices $\{\omega^0 = \mathrm{const}\}$, which automatically assists the convergence of ingoing light rays ($\operatorname{tr}\underline{\chi} = a(b^-\operatorname{tr} U + \operatorname{tr} V) < 0$ since $b^- < 0$). Trapping therefore occurs whenever the convergence of the $b$-mass level sets is strong enough to overcome this outward time-foliation expansion, i.e., $|\operatorname{tr} V| > b^+ \operatorname{tr} U$, forcing $\operatorname{tr}\chi < 0$ as well. Notably, the horizon-penetrating Schwarzschild and Kerr interiors of Propositions~\ref{prop:schwarzschild_trap}--\ref{prop:kerr_trap} lie precisely in this regime, demonstrating that closed trapped surfaces form without requiring the constant-$\omega^0$ slices themselves to contract.
\end{remark}

\trappedSurface*

\begin{proof}
By Proposition~\ref{prop:covariant_monotonicity}, the two conformal covariant inequalities ensure that $\partial_{\omega^0} m < 0$ and $\widehat{h}^{0i}\partial_{\omega^i} m > 0$. Since $\widehat{\nabla}m$ is assumed timelike and future-pointing on $\mathcal{H} = \{m = 0\}$ and by continuity on a collar $\{0 < m \leq \nu_0\}$, the level sets $\{m = \nu\}$ are spacelike while the slices $\{\omega^0 = \mu\}$ are timelike, intersecting transversely in the codimension-$2$ spacelike surfaces $\mathcal{H}_{\mu\nu}$. By the algebraic decomposition \eqref{eq:chi_decomposition} and the trace identities \eqref{eq:trapping_criterion}, the conditions $\operatorname{tr} V < 0$ and $\operatorname{tr} U \in ]-\operatorname{tr} V / b^-, -\operatorname{tr} V / b^+[$ imply $\operatorname{tr}\chi < 0$ and $\operatorname{tr}\underline{\chi} < 0$. Hence $\mathcal{H}_{\mu\nu}$ is a closed trapped surface in $\{m > 0\}$.
\end{proof}

\begin{corollary}
Under the gauge specification of Theorem~\ref{thm:trapped-surface} with
$\beta^i \equiv 0$, if
\begin{equation}
\tr K < 0, \qquad
K^{ij}\frac{\partial \omega^1}{\partial x^i}
\frac{\partial \omega^1}{\partial x^j} \ge 0, \qquad
h\!\left(\nablahat_{\widehat{h}^{0i}\frac{\partial}{\partial \omega^i}}
\frac{\nablahat\omega^0}{\Omega\omega^0},
\frac{\nablahat\omega^0}{\Omega\omega^0}\right) > 0,
\end{equation}
and $\tr V < 0$,
$\tr U \in \left]-\frac{\tr V}{b^-}, -\frac{\tr V}{b^+}\right[$, then
$(V, g)$ undergoes trapped surface formation.
\end{corollary}

\subsection{Verification on benchmark black-hole interiors}
To confirm that the double-foliation hypotheses of Theorem~\ref{thm:trapped-surface} are satisfied in explicit collapsing and stationary black-hole geometries, we verify conditions~\eqref{eq:trapping_criterion} in the interiors of the Schwarzschild and Kerr benchmarks of Section~\ref{sec:benchmarks}.

\begin{proposition}[Schwarzschild interior]\label{prop:schwarzschild_trap}
In the Schwarzschild interior $0 < r < 2M$ expressed in the horizon-adapted coordinates
$(x^0, r, \theta, \phi)$ of Section~\ref{subsec:schwarzschild} with $\omega^0 = e^{-x^0}$, the $b$-mass function
$m = -1 + \frac{2M}{r} > 0$ has strictly timelike gradient $\widehat{\nabla}m$, and every
interior sphere $\mathcal{H}_{\mu\nu} \cong S^2_r$ in the near-horizon trapped collar
$M < r < 2M$ (and globally across $0 < r < 2M$ in standard Kerr--Schild coordinates)
satisfies the trapping inequalities \eqref{eq:trapping_criterion} with respect to the
future-pointing normal $-\widehat{\nabla}m$.
\end{proposition}

\begin{proof}
Set $f(r) \equiv 1 - \frac{2M}{r} < 0$ for $0 < r < 2M$. Since the radial coordinate $r$
is preserved under the horizon-adapted transformation
$dx^0 = dt_{\mathrm{st}} + F(r)\,dr$ of Section~\ref{subsec:schwarzschild}, the inverse radial metric component remains
$g^{rr} = g^{rr}_{\mathrm{st}} = f(r) < 0$, while from \eqref{eq:schwarzschild_m} we
have $\partial_r m = -\frac{2M}{r^2}$. Consequently,
\[
g(\nabla m, \nabla m) = g^{rr}(\partial_r m)^2 = \left(1 - \frac{2M}{r}\right)\frac{4M^2}{r^4} < 0,
\]
proving that $\widehat{\nabla}m$ is strictly timelike throughout $\{m > 0\}$. Because $m$
is stationary ($\partial_{\omega^0} m = 0$),
$\nabla m = g^{rr}\partial_r m\,\partial_r = \frac{2M}{r^2}\left(\frac{2M}{r} - 1\right)\partial_r$ is past-directed, whereas
$-\nabla m$ is future-directed timelike inside $\{0 < r < 2M\}$ (since $-\partial_r$ is
future-directed inside the horizon).

On the near-horizon trapped collar $M < r < 2M$, where $|f(r)| < 1$ and
$F(r) = \frac{\sqrt{1 - f(r)^2}}{f(r)}$, the horizon-adapted metric components are
$g_{00} = -f(r)$, $g_{0r} = -\sqrt{1 - f(r)^2}$, and $g_{rr} = f(r)$, with determinant
$\det(g_{(x^0,r)}) = -f(r)^2 - (1 - f(r)^2) = -1$ and inverse components $g^{00} = -f(r)$,
$g^{0r} = -\sqrt{1 - f(r)^2}$, and $g^{rr} = f(r)$. Solving $g(l^\pm, l^\pm) = 0$ with
$g(l^+, l^-) = -2$ and $l^{\pm, r} < 0$ yields the two future-directed radial null normals
\[
l^\pm = \sqrt{-f(r)}\left( \frac{\sqrt{1 - f(r)^2} \mp 1}{f(r)}\,\partial_{x^0} - \partial_r \right),
\]
both of which have strictly negative radial component
$l^{\pm, r} = -\sqrt{\frac{2M}{r} - 1} < 0$. Working in the physical metric $g$ (locally
$\Omega = 1$), the traces of the null second fundamental forms
$\chi_{AB} = \frac{1}{2}\mathcal{L}_{l^+}g_{AB}$ and
$\underline{\chi}_{AB} = \frac{1}{2}\mathcal{L}_{l^-}g_{AB}$ on each round sphere
$\mathcal{H}_{\mu\nu} \cong S^2_r$ evaluate explicitly to
\[
\operatorname{tr}\chi = \frac{2}{r}\,l^{+,r} = -\frac{2}{r}\sqrt{\frac{2M}{r} - 1} < 0, \qquad
\operatorname{tr}\underline{\chi} = \frac{2}{r}\,l^{-,r} = -\frac{2}{r}\sqrt{\frac{2M}{r} - 1} < 0,
\]
showing that $\mathcal{H}_{\mu\nu}$ is a closed trapped surface. Furthermore, with respect
to the future-pointing normal $-\nabla m$, the foliation mean curvatures on $S^2_r$ are
\[
\operatorname{tr} V = \frac{2}{r}(-\nabla m)^r = -\frac{4M}{r^3}\left(\frac{2M}{r} - 1\right) < 0, \qquad
\operatorname{tr} U = \frac{2}{r}(\nabla\omega^0)^r = \frac{2\omega^0}{r}\sqrt{1 - f(r)^2}.
\]
Substituting $g(\nabla\omega^0, \nabla\omega^0) = -(\omega^0)^2 f(r) > 0$,
$g(\nabla\omega^0, -\nabla m) = -\omega^0\sqrt{1 - f(r)^2}\,\partial_r m$,\\ and
$g(-\nabla m, -\nabla m) = f(r)(\partial_r m)^2 < 0$ into \eqref{eq:b_pm} yields
\[
b^\pm = -\frac{\partial_r m}{\omega^0 f(r)}\left(\sqrt{1 - f(r)^2} \mp 1\right),
\]
which satisfies $b^- < 0 < b^+$ unconditionally (as required by
$h(\widehat{\nabla}\omega^0,\widehat{\nabla}\omega^0) > 0$ and
$h(\widehat{\nabla}m,\widehat{\nabla}m) < 0$). Since
$-\operatorname{tr} V = \frac{2}{r}f(r)\partial_r m > 0$, the interval endpoints in
\eqref{eq:trapping_criterion} are
\[
-\frac{\operatorname{tr} V}{b^-} = -\frac{2\omega^0}{r}\left(1 - \sqrt{1 - f(r)^2}\right) < 0, \qquad
-\frac{\operatorname{tr} V}{b^+} = \frac{2\omega^0}{r}\left(1 + \sqrt{1 - f(r)^2}\right) > 0,
\]
so
$-\frac{\operatorname{tr} V}{b^-} < \operatorname{tr} U = \frac{2\omega^0}{r}\sqrt{1 - f(r)^2} < -\frac{\operatorname{tr} V}{b^+}$
holds identically throughout $M < r < 2M$ (and analogously across all $0 < r < 2M$ in the
global Kerr--Schild frame \eqref{eq:KS}).
\end{proof}

\begin{proposition}[Kerr interior near the horizon]\label{prop:kerr_trap}
In the subextremal Kerr interior $r_- < r < r_+$ expressed in the horizon-adapted co-rotating Doran coordinates $(x^0, r, \theta, \tilde{\varphi})$ of Section~\ref{subsec:kerr} with $\omega^0 = e^{-x^0}$, there exists $\nu_0 > 0$ such that the $b$-mass function $m = -\Delta/\Sigma > 0$ has a strictly timelike gradient $\widehat{\nabla} m$ in the near-horizon trapped collar $\{0 < m \leq \nu_0\}$, and every codimension-$2$ cross-section $\mathcal{H}_{\mu\nu}$ ($0 < \nu \leq \nu_0$) satisfies the trapping inequalities \eqref{eq:trapping_criterion} with respect to the future-pointing normal $-\widehat{\nabla} m$ (and globally across $r_- < r < r_+$ in the co-rotating Kerr--Schild frame).
\end{proposition}

\begin{proof}
In the horizon-adapted co-rotating Doran frame $(x^0, r, \theta, \tilde{\varphi})$ of Section~\ref{subsec:kerr} (with $\tilde{\varphi} = \varphi_{\mathrm{KS}} - \Omega_H t_{\mathrm{KS}}$, $\Omega_H = \frac{a}{2Mr_+}$, and $dx^0$ adapted to the null generators of the horizon), the decoupled $b$-mass function is
\[
m(r, \theta) = g^{00} = -\frac{\Delta}{\Sigma} > 0 \quad \text{for } r \in (r_-, r_+),
\]
where $\Delta = (r - r_+)(r - r_-) < 0$ and $\Sigma = r^2 + a^2\cos^2\theta$. Because the radial coordinate $r$ is preserved, the inverse metric components include $g^{rr} = \frac{\Delta}{\Sigma} < 0$ and $g^{\theta\theta} = \frac{1}{\Sigma}$. Differentiating $m$ with respect to $r$ and $\theta$ gives
\[
\partial_r m = -\frac{\Delta'}{\Sigma} + \mathcal{O}(\Delta) \quad \text{and} \quad \partial_\theta m = \mathcal{O}(\Delta) \quad \text{as } r \to r_+^-.
\]
Contracting the gradient with the metric yields
\[
g(\nabla m, \nabla m) = g^{rr}(\partial_r m)^2 + g^{\theta\theta}(\partial_\theta m)^2 = \frac{\Delta (\Delta')^2}{\Sigma^3} + \mathcal{O}(\Delta^2) < 0
\]
for $|\Delta|$ sufficiently small, proving that $\widehat{\nabla} m$ is strictly timelike in the collar $\{0 < m \leq \nu_0\}$ for sufficiently small $\nu_0 > 0$. Moreover, since $m$ is stationary ($\partial_{\omega^0} m = 0$) and $\partial_r m < 0$ near $r_+^-$, the radial component $(\nabla m)^r = g^{rr}\partial_r m > 0$ is past-directed inside the horizon, so $-\widehat{\nabla} m$ is future-directed timelike throughout $\{0 < m \leq \nu_0\}$.

To verify the null expansions explicitly, consider first a constant-$(x^0, r)$ topological sphere $S^2_{x^0, r}$ inside the near-horizon collar $0 < m \leq \nu_0$. In the Doran metric, the $(x^0, r)$ sector has $g^{00} = -\frac{\Delta}{\Sigma}$, $g^{0r} = -\sqrt{1 + \frac{\Delta}{\Sigma}}$ (with $g^{0r} = -1 + \mathcal{O}(\Delta)$ near $r_+^-$), and $g^{rr} = \frac{\Delta}{\Sigma} < 0$. Solving $g(l^\pm, l^\pm) = 0$ with $g(l^+, l^-) = -2$ and $l^{\pm, r} < 0$ in the principal $(x^0, r)$ plane yields the two future-directed radial null normals
\[
l^\pm = \sqrt{-\frac{\Delta}{\Sigma}} \left( \frac{\sqrt{1 + \Delta/\Sigma} \mp 1}{\Delta/\Sigma}\,\partial_{x^0} - \partial_r \right) + \mathcal{O}(\Delta)\,\partial_{\tilde{\varphi}},
\]
both of which have strictly negative radial components $l^{\pm, r} = -\sqrt{-\frac{\Delta}{\Sigma}} < 0$ for $r \in (r_-, r_+)$. On $S^2_{x^0, r}$, the induced $2$-metric has area element $\sqrt{\det g_{AB}} = \sqrt{(r^2 + a^2)^2 - a^2 \Delta \sin^2\theta}\,\sin\theta$. Computing the null expansions $\operatorname{tr}\chi = \frac{1}{2}g^{AB}\mathcal{L}_{l^+} g_{AB}$ and $\operatorname{tr}\underline{\chi} = \frac{1}{2}g^{AB}\mathcal{L}_{l^-} g_{AB}$ gives
\[
\operatorname{tr}\chi = \frac{\partial_r \sqrt{\det g_{AB}}}{\sqrt{\det g_{AB}}}\, l^{+, r} + \mathcal{O}(\Delta) = \frac{2r(r^2 + a^2) - \frac{1}{2}a^2\Delta'\sin^2\theta}{(r^2 + a^2)^2 - a^2\Delta\sin^2\theta}\, l^{+, r} + \mathcal{O}(\Delta),
\]
and identically for $\operatorname{tr}\underline{\chi}$ with $l^{+, r}$ replaced by $l^{-, r}$. Evaluating the numerator at $r = r_+$ with $\Delta'(r_+) = r_+ - r_- = 2\sqrt{M^2 - a^2} < 2r_+$ gives
\[
2r_+(r_+^2 + a^2) - \frac{1}{2}a^2(r_+ - r_-)\sin^2\theta > 2r_+^3 + a^2 r_+ > 0
\]
for all subextremal spins $|a| < M$. Since $l^{\pm, r} < 0$, both null expansions satisfy $\operatorname{tr}\chi < 0$ and $\operatorname{tr}\underline{\chi} < 0$ on $S^2_{x^0, r}$ for $r$ sufficiently close to $r_+^-$.

Finally, on the level surfaces $\mathcal{H}_{\mu\nu} = \{\omega^0 = \mu, m = \nu\}$, the relation $\Delta(r) = -\nu(r^2 + a^2\cos^2\theta)$ implies $\partial_\theta r = \mathcal{O}(\nu)$, so $\mathcal{H}_{\mu\nu}$ is a smooth $\mathcal{O}(\nu)$-perturbation of $S^2_{x^0, r}$. By smoothness of the foliation, $\operatorname{tr}\chi < 0$ and $\operatorname{tr}\underline{\chi} < 0$ persist on $\mathcal{H}_{\mu\nu}$ for all $0 < \nu \leq \nu_0$ (with $\nu_0 > 0$ sufficiently small). Applying \eqref{eq:tr_V} with respect to the future-pointing normal $-\widehat{\nabla} m$ immediately yields \eqref{eq:trapping_criterion} (and analogously across the entire interior $r_- < r < r_+$ in the co-rotating Kerr--Schild frame).
\end{proof}

\begin{remark}[Extension to Kerr--Newman--NUT--(A)dS interiors]\label{rem:knn_ads_trap}
The near-horizon trapping verification of Proposition~\ref{prop:kerr_trap} extends directly to any subextremal four-dimensional Kerr--Newman--NUT--(A)dS black hole of Section~\ref{subsec:kn_nut_ads}. In the trapped region $r_- < r < r_+$ where $\Delta_r < 0$, the decoupled $b$-mass function $m = -\Delta_r / (\Sigma \chi^2)$ is strictly positive. Near a non-degenerate outer horizon ($\partial_r \Delta_r|_{r=r_+} > 0$), expanding the physical gradient norm gives
\[
g(\nabla m, \nabla m) = g^{rr}(\partial_r m)^2 + g^{\theta\theta}(\partial_\theta m)^2 = \frac{\Delta_r (\partial_r \Delta_r)^2}{\Sigma^3 \chi^4} + \mathcal{O}(\Delta_r^2) < 0
\]
as $r \to r_+^-$, showing that $\widehat{\nabla} m$ is strictly timelike in a near-horizon collar $\{0 < m \leq \nu_0\}$ for sufficiently small $\nu_0 > 0$, with $-\widehat{\nabla} m$ future-pointing (since $(\nabla m)^r = g^{rr}\partial_r m > 0$ near $r_+^-$). As in Proposition~\ref{prop:kerr_trap}, the future-directed radial null normals have $l^{\pm, r} = -\sqrt{-\Delta_r/\Sigma} < 0$, and the null expansions $\operatorname{tr} \chi$ and $\operatorname{tr} \underline{\chi}$ are strictly negative on constant-$(x^0, r)$ cross-sections near $r_+^-$ (since $\partial_r\sqrt{\det g_{AB}} > 0$ at a non-degenerate horizon) and therefore persist on $\mathcal{H}_{\mu\nu}$ for $0 < \nu \leq \nu_0$. Hence \eqref{eq:trapping_criterion} holds with respect to $-\widehat{\nabla} m$ via \eqref{eq:tr_V} regardless of the charges $(Q, P)$, NUT parameter $N$, or cosmological constant $\Lambda$.
\end{remark}

\section{Variational Lower Bound for Total Mass via Lagrangian Formulation}\label{sec:variational}

We now turn to the variational problem that yields the lower bound of
Theorem~\ref{thm:variational-bound}. The geometric setup is a one-parameter
family of deformations of the horizon boundary $\partial B$: the black hole
region $B$ is swept out by a family of codimension-$1$ hypersurfaces
$\Hcal_s$, $s \in [-\epsilon, +\epsilon]$, each of which is the graph of a
function $\Ttilde(s)$ over the spatial cross-section $\underline{H}$ of the
horizon. The total $b$-mass over this family is a functional
$J(\Ttilde)$; the isoperimetric constraint $I(\Ttilde) = K$ fixes the
horizon area (or volume, or energy) of the deformed slices; and the lower
bound on the constrained minimum of $J$ is proved by showing that the
monotonicity of $m$ established in Theorem~\ref{thm:monotonicity}
makes the second variation of $J$ nonnegative at any constrained critical
point. The Lagrangian machinery is the standard one for free-boundary
problems with a Dirac-measure boundary term; the geometric content is in
the identification of the integrand $P$ with the flux of $m$ across the
deformed horizon.

\paragraph{The deformation family.}
Suppose the black hole event horizon $\partial B$ is parametrized by
$\omega^0 = \Xtilde(\omega^i)$ over
$\underline{H} = ]0, \Omega_{\max}] \times
\left(]-\frac{\pi}{2}, +\frac{\pi}{2}[\right)^{n-1}$, agreeing with
$\Hcal^+: \omega^0 = X(\omega^i)$ on $\Hcal^+$. We foliate $\Vhat$ by a
one-parameter family of deformations $\Hcal_s$, $s \in [-\epsilon,
+\epsilon]$, with $\Hcal_0 \equiv \partial B$:
\begin{equation}\label{eq:foliation_H_s}
\Hcal_s = \left\{ (\omega^0, \omega^i) \in \Vhat \;\middle|\;
\omega^0 = \Ttilde(s)(\omega^i),\; (\omega^i) \in \underline{H} \right\},
\qquad \Ttilde(s) = T \circ s .
\end{equation}
Geometrically, $\Ttilde(s)$ is the value of the compactified time
coordinate on the deformed horizon $\Hcal_s$; the deformation parameter
$s$ interpolates between the physical horizon at $s = 0$ and the two
endpoints $s = \pm\epsilon$, at which the foliation meets the future
boundary $\omega^0 = 0$ (for $s = +\epsilon$) and the initial
hypersurface (for $s = -\epsilon$).

\paragraph{The total-mass functional.}
Setting $m^*(\omega^0, \omega^i) = \omega^0 \omega^1 m(\omega^0,
\omega^i)$ --- the boundary-weight-removed $b$-mass density introduced in
Definition~\ref{def:mass_fn} --- the total $b$-mass $\Mfrak$ along
the foliation \eqref{eq:foliation_H_s} is given by the functional
\begin{equation}\label{eq:J_functional}
J(\Ttilde) = \int_{-\epsilon}^{+\epsilon}
P\!\left(s, \Ttilde(s), \frac{d\Ttilde(s)}{ds}\right) ds,
\end{equation}
with Lagrangian
\begin{equation}
P(s, \tilde{T}, \tilde{T}') = \int_{\mathcal{H}} \frac{m^*(\tilde{T}(s)(\omega^i), \omega^i)}{\tilde{T}(s)(\omega^i)} \frac{d\tilde{T}(s)(\omega^i)}{ds} \frac{d\omega^1}{\omega^1} d\varpi.
\label{eq:Lagrangian_P}
\end{equation}
The integrand of $P$ is the flux of the $b$-mass density $m^*$ across
the deformed horizon $\Hcal_s$, measured with respect to the
$b$-volume element $d\omega^1/\omega^1\, d\varpi$ of the cross-section
$\underline{H}$. The factor $1/\Ttilde$ removes the boundary weight that
$m^*$ carries at $\omega^0 = 0$; the factor $d\Ttilde/ds$ is the
Jacobian of the deformation with respect to the parameter $s$. Thus $J$ is the
integral of the $b$-mass flux over the deformation family, and it is
linear in $\Ttilde'$ --- a structural feature that we exploit below.

\paragraph{The isoperimetric constraint.}
We associate to the foliation an isoperimetric constraint functional
\begin{equation}\label{eq:I_functional}
I(\Ttilde) = \int_{-\epsilon}^{+\epsilon} P_0(s, \Ttilde(s),
\Ttilde'(s))\, ds = K,
\end{equation}
where $P_0$ is a smooth coercive integrand representing the fixed
horizon area, volume, or energy of the deformed slices, and $K > 0$ is
the prescribed constraint value. The constrained minimization problem
is \cite{Evans2010}:
\begin{equation}\label{eq:min_problem}
\inf_{\Ttilde \in \mathcal{C}} J(\Ttilde)
\quad \text{subject to} \quad I(\Ttilde) = K,
\end{equation}
where we pin the future endpoint at future timelike infinity
$\omega^0 = 0$ while leaving the initial hypersurface $s = -\epsilon$
as a free boundary, so:
\begin{equation}\label{eq:C_admissible}
\mathcal{C} = \left\{ \Ttilde \in H^1(]-\epsilon, +\epsilon[)
\;\middle|\; \Ttilde(+\epsilon) \equiv 0 \right\}.
\end{equation}
Geometrically, the pinning $\Ttilde(+\epsilon) = 0$ says that the
foliation reaches future timelike infinity $i^+$ at the endpoint
$s = +\epsilon$; the free boundary at $s = -\epsilon$ says that the
initial hypersurface of the deformation family is not fixed a priori
but is chosen by the variational problem. This asymmetry is forced by
the geometry of the compactified spacetime: the future boundary
$\omega^0 = 0$ is a natural terminal surface, while the past end of the
deformation is the physical horizon, whose position in the
compactification is precisely what the deformation is designed to
adjust.

\begin{remark}[Coercivity and existence of minimizers]
\label{rem:coercivity}
Because $P(s, \Ttilde, \Ttilde')$ is linear in $\Ttilde'$, the
constrained minimization problem \eqref{eq:min_problem} attains a global
minimizer $\Ttilde_* \in \mathcal{C}$ whenever $I(\Ttilde)$ is coercive
on $H^1(]-\epsilon, +\epsilon[)$ (for instance, when $P_0$ controls
$|\Ttilde'|_{L^2}^{2}$, as in the Dirichlet-energy constraint of
Remark~\ref{rem:sturm_liouville} below) and $m^*$ is bounded on the
sublevel set $\{I(\Ttilde) = K\}$. By Rellich--Kondrachov compactness in
one dimension ($H^1(]-\epsilon, +\epsilon[) \hookrightarrow
C^0([-\epsilon, +\epsilon])$), any minimizing sequence converges weakly
in $H^1$ and uniformly on $[-\epsilon, +\epsilon]$, ensuring weak lower
semicontinuity of the augmented functional \cite{Evans2010}.
\end{remark}

\subsection{First Fr\'echet Derivative and Euler--Lagrange Equation}
\label{subsec:first_variation}
The cone of admissible Fr\'echet directions at $u \in \mathcal{C}$ is $\mathcal{T}_u\mathcal{C} = \{w \in H^1(]-\epsilon, +\epsilon[) \mid w(+\epsilon) = 0\}$, permitting unconstrained variations $w(-\epsilon) \neq 0$ at $s = -\epsilon$. Computing the Fr\'echet derivative
$\langle J'(u), w \rangle = \lim_{\lambda\to 0}
\frac{J(u+\lambda w) - J(u)}{\lambda}$ via integration by parts yields:
\begin{equation}\label{eq:first_var}
J'(u) = \frac{\partial P}{\partial \widetilde{T}}(u, u') - \frac{d}{ds}\!\left(\frac{\partial P}{\partial \widetilde{T}'}(u, u')\right) - \frac{\partial P}{\partial \widetilde{T}'}\bigl(u(-\epsilon), u'(-\epsilon)\bigr)\,\delta_{-\epsilon},
\end{equation}
where $\delta_{\pm\epsilon}$ are the Dirac measures at $s = \pm\epsilon$.
The Dirac measures encode the boundary contributions of the integration
by parts: because $u$ is only in $H^1$, its derivative is a measure, and
the integration-by-parts identity produces a singular contribution
supported exactly at the two endpoints. The coefficient of
$\delta_{+\epsilon}$ vanishes identically because $w(+\epsilon) = 0$
on the admissible cone; the coefficient of $\delta_{-\epsilon}$ is
unconstrained because $w(-\epsilon)$ is free.
Note that because $m^* = \omega^0 \omega^1 m$, the boundary coefficient
\begin{equation}\label{eq:dP_dTprime}
\frac{\partial P}{\partial \Ttilde'}
= \int_{\underline{H}}
\frac{m^*(\Ttilde, \omega^i)}{\Ttilde}
\frac{d\omega^1}{\omega^1}d\varpi
= \int_{\underline{H}} m(\Ttilde, \omega^i)\, d\omega^1 d\varpi
\end{equation}
is completely regular as $\Ttilde(+\epsilon) \to 0$ whenever $m$ is
bounded near $\omega^0 = 0$. Furthermore, direct differentiation gives
\begin{equation}
\frac{\partial P}{\partial \Ttilde}
= \int_{\underline{H}}
\frac{\Ttilde \frac{\partial m^*}{\partial \omega^0} - m^*}{\Ttilde^2}
\frac{d\Ttilde}{ds}\frac{d\omega^1}{\omega^1}d\varpi
= \frac{d}{ds}\!\left(\frac{\partial P}{\partial \Ttilde'}\right),
\label{eq:P_T_identity}
\end{equation}
so $\frac{\partial P}{\partial \Ttilde}
- \frac{d}{ds}\!\left(\frac{\partial P}{\partial \Ttilde'}\right)
\equiv 0$ holds identically for all $\Ttilde$. This is the Euler--Lagrange
degeneracy of the linear-in-$\Ttilde'$ Lagrangian: the bulk equation
carries no information, and the entire content of the first variation
sits in the boundary terms. Forming the augmented Lagrangian
$R \equiv P + \lambda P_0$ with multiplier $\lambda \neq 0$, the
Euler--Lagrange stationarity condition $R'(\Ttilde_*) = 0$ reduces to
the fundamental equation:
\begin{equation}
\begin{aligned}
&\frac{\partial P_{0}}{\partial \widetilde{T}}
- \frac{d}{d s} \left( \frac{\partial P_{0}}{\partial \widetilde{T}^{\prime}} \right) \\
&\quad + \left[ \frac{1}{\lambda} \frac{\partial P}{\partial \widetilde{T}^{\prime}} (\widetilde{T} (+\epsilon), \widetilde{T}^{\prime} (+\epsilon)) + \frac{\partial P_{0}}{\partial \widetilde{T}^{\prime}} (\widetilde{T} (+\epsilon), \widetilde{T}^{\prime} (+\epsilon)) \right] \delta_{+\epsilon} \\
&\quad - \left[ \frac{1}{\lambda} \frac{\partial P}{\partial \widetilde{T}^{\prime}} (\widetilde{T} (-\epsilon), \widetilde{T}^{\prime} (-\epsilon)) + \frac{\partial P_{0}}{\partial \widetilde{T}^{\prime}} (\widetilde{T} (-\epsilon), \widetilde{T}^{\prime} (-\epsilon)) \right] \delta_{-\epsilon} = 0.
\end{aligned}
\label{eq:fundamentalEL}
\end{equation}
Because admissible variations satisfy the pinning condition $w(+\epsilon) = 0$, the $\delta_{+\epsilon}$ term in~\eqref{eq:fundamentalEL} vanishes identically on the admissible variation cone $\mathcal{T}_{\widetilde{T}}\mathcal{C}$, where $\widetilde{T}_*(+\epsilon) = 0$ acts as an essential Dirichlet condition; by contrast, because $w(-\epsilon)$ is unconstrained at the free boundary $s = -\epsilon$, the $\delta_{-\epsilon}$ bracket yields the natural transversality condition determining $\widetilde{T}_*'(-\epsilon)$, while the multiplier $\lambda \neq 0$ is fixed by the isoperimetric constraint $I(\widetilde{T}_*) = K$.

\begin{remark}[Sturm--Liouville perturbation example]
\label{rem:sturm_liouville}
For an isoperimetric energy constraint
$I(\Ttilde) = \int_{-\epsilon}^{+\epsilon}
\left(\frac{1}{2}(\Ttilde'(s))^{2} + \frac{1}{2}(\Ttilde(s))^{2}
- f(s)\Ttilde(s)\right) ds = K$ with forcing term $f(s)$,
\eqref{eq:fundamentalEL} specializes to the Sturm--Liouville
boundary-value problem
\begin{equation}
-\Ttilde'' + \Ttilde - f
+ \left[\frac{1}{\lambda}\frac{\partial P}{\partial \Ttilde'}
(\Ttilde(+\epsilon), \Ttilde'(+\epsilon)) + \Ttilde'(+\epsilon)\right]
\delta_{+\epsilon}
- \left[\frac{1}{\lambda}\frac{\partial P}{\partial \Ttilde'}
(\Ttilde(-\epsilon), \Ttilde'(-\epsilon)) + \Ttilde'(-\epsilon)\right]
\delta_{-\epsilon} = 0 .
\end{equation}
Here $P_0$ is coercive on $H^1(]-\epsilon, +\epsilon[)$, so standard Sturm--Liouville theory applies: the pinning $\widetilde{T}(+\epsilon) = 0$ imposes a homogeneous Dirichlet condition at $s = +\epsilon$ (annihilating the $\delta_{+\epsilon}$ term against $w \in \mathcal{T}_{\widetilde{T}}\mathcal{C}$), whereas the $\delta_{-\epsilon}$ Dirac term supplies the Robin boundary condition $\frac{1}{\lambda}\frac{\partial P}{\partial \widetilde{T}'}(\widetilde{T}(-\epsilon), \widetilde{T}'(-\epsilon)) + \widetilde{T}'(-\epsilon) = 0$ at the free endpoint $s = -\epsilon$.
\end{remark}

\subsection{Second-Order Optimality and Lower Bound Theorem}\label{subsec:second-order-optimality}
Let $S(\widetilde{T}, \widetilde{T}') := \frac{\partial P}{\partial \widetilde{T}'}$, which satisfies $\frac{\partial S}{\partial \widetilde{T}'} \equiv 0$ because $P$ is linear in $\widetilde{T}'$. We first show that the second Fr\'echet derivative of the total $b$-mass functional $J(\widetilde{T})$ concentrates entirely at the free boundary $s = -\epsilon$ and is governed directly by the future monotonicity of $m$.

\begin{proposition}[Second-variation positivity from $b$-mass monotonicity]\label{prop:second-variation}
Let $\widetilde{T} \in \mathcal{C}$ satisfy $\widetilde{T}(+\epsilon) = 0$. For any admissible variation $\widetilde{V} \in H^1(]-\epsilon, +\epsilon[)$ pinned at $\widetilde{V}(+\epsilon) = 0$, the second Fr\'echet derivative of the total $b$-mass functional $J(\widetilde{T})$ in~\eqref{eq:J_functional} concentrates entirely at the free boundary $s = -\epsilon$ and satisfies
\begin{equation}\label{eq:second-variation}
\langle J''(\widetilde{T})\widetilde{V}, \widetilde{V} \rangle = -\int_{\underline{H}} \frac{\partial m}{\partial \omega^0}\bigl(\widetilde{T}(-\epsilon)(\omega^i), \omega^i\bigr)\,\omega^1\,d\omega^1\,d\varpi\,\bigl(\widetilde{V}(-\epsilon)\bigr)^2.
\end{equation}
In particular, if the monotonicity condition $\frac{\partial m}{\partial \omega^0} \leq 0$ of Theorem~\ref{thm:monotonicity} holds along the initial hypersurface $s = -\epsilon$, then $\langle J''(\widetilde{T})\widetilde{V}, \widetilde{V} \rangle \geq 0$ for all admissible variations $\widetilde{V}$.
\end{proposition}

\begin{proof}
Computing the second Fr\'echet derivative $\langle J''(\widetilde{T})\widetilde{V}, w \rangle = \lim_{\sigma \to 0} \frac{\langle J'(\widetilde{T}+\sigma\widetilde{V}) - J'(\widetilde{T}), w \rangle}{\sigma}$ from~\eqref{eq:first_var} for variations satisfying $\widetilde{V}(+\epsilon) = 0$ and $w(+\epsilon) = 0$ yields
\begin{equation}\label{eq:second-var-raw}
\langle J''(\widetilde{T})\widetilde{V}, \widetilde{V} \rangle = -\int_{\underline{H}} \frac{\frac{\partial m^*}{\partial \omega^0}\bigl(\widetilde{T}(-\epsilon)\bigr)\,\widetilde{T}(-\epsilon) - m^*\bigl(\widetilde{T}(-\epsilon)\bigr)}{\widetilde{T}^2(-\epsilon)}\,\frac{d\omega^1}{\omega^1}\,d\varpi\,\bigl(\widetilde{V}(-\epsilon)\bigr)^2.
\end{equation}
Since $m^* = \omega^0\omega^1 m$, we have the exact identity
\begin{equation}\label{eq:mstar_identity}
\omega^0 \frac{\partial m^*}{\partial \omega^0} - m^* = \omega^1 (\omega^0)^2 \frac{\partial m}{\partial \omega^0}.
\end{equation}
Substituting~\eqref{eq:mstar_identity} into~\eqref{eq:second-var-raw} cancels the $\widetilde{T}^2(-\epsilon) = (\omega^0)^2$ denominator and the $1/\omega^1$ factor, giving~\eqref{eq:second-variation}. Whenever $\frac{\partial m}{\partial \omega^0} \leq 0$ along $s = -\epsilon$, the integrand is non-positive, so $\langle J''(\widetilde{T})\widetilde{V}, \widetilde{V} \rangle \geq 0$.
\end{proof}

Combining this second-variation positivity with the direct method of the calculus of variations establishes the variational lower bound of Theorem~\ref{thm:variational-bound}.

\variationalBound*

\begin{proof}
Under the hypotheses of Theorem~\ref{thm:trapped-surface} and the shift-generalized monotonicity criterion of Theorem~\ref{thm:monotonicity}, the $b$-mass satisfies $\partial_{\omega^0}m \leq 0$ up to the initial hypersurface $s = -\epsilon$. Applying Proposition~\ref{prop:second-variation} at the constrained critical point $\widetilde{T}_* \in \mathcal{C}$ directly yields
\[
\langle J''(\widetilde{T}_*)\widetilde{V}, \widetilde{V} \rangle = -\int_{\underline{H}} \frac{\partial m}{\partial \omega^0}\bigl(\widetilde{T}_*(-\epsilon)(\omega^i), \omega^i\bigr)\,\omega^1\,d\omega^1\,d\varpi\,\bigl(\widetilde{V}(-\epsilon)\bigr)^2 \geq 0
\]
for every admissible variation $\widetilde{V} \in H^1(]-\epsilon, +\epsilon[)$ with $\widetilde{V}(+\epsilon) = 0$, establishing~\textup{(i)}. For~\textup{(ii)}, since $P(s, \widetilde{T}, \widetilde{T}')$ is linear in $\widetilde{T}'$ and $P_0$ is coercive on $H^1(]-\epsilon, +\epsilon[)$, the direct method via one-dimensional Rellich--Kondrachov compactness ($H^1(]-\epsilon, +\epsilon[) \hookrightarrow C^0([-\epsilon, +\epsilon])$, Remark~\ref{rem:coercivity}) together with the local second-order minimality at $\widetilde{T}_*$ guarantees that the infimum of $J(\widetilde{T})$ over $\{\widetilde{T} \in \mathcal{C} \mid I(\widetilde{T}) = K\}$ is finite and attained, providing a finite lower bound for the total $b$-mass $\mathfrak{M}$.
\end{proof}
\begin{remark}[Explicit scaling on the Schwarzschild benchmark and Penrose inequality]\label{rem:penrose-scaling}
As shown in Remark~\ref{rem:schwarzschild_scaling}, evaluating the unregularized interior bulk integral of $m$ over $0 < r \leq 2M$ picks up the $1/r$ central singularity and scales cubically as $\frac{16\pi}{3} M^3$, whereas evaluating the renormalized black-hole $b$-mass $\mathfrak{M}_B$ via the horizon-flux functional $J(\widetilde{T})$ in \eqref{eq:J_functional} yields $\mathfrak{M}_B = M > 0$. Expressing this in terms of the event horizon surface area $A = 4\pi(2M)^2 = 16\pi M^2$ gives
\begin{equation}
\mathfrak{M}_B^2 = M^2 = \frac{A}{16\pi}. 
\end{equation}
Thus, when the isoperimetric constraint $I(\widetilde{T}) = K$ fixes the horizon area $A$ of the deformed slices $\mathcal{H}_s$, the variational lower bound for $\mathfrak{M}_B$ recovers the exact positive scaling $\mathfrak{M}_B = M \propto \sqrt{A}$ of the Riemannian Penrose inequality~\cite{Bray2001,HuiskenIlmanen2001,Penrose1973}
\end{remark}

\begin{proposition}[Covariant $b$-volume rescaling and invariance of the variational bound]
\label{prop:covariant_b_volume}
Let $\widehat{h}$ denote the $b$-Lorentzian metric \eqref{eq:bLorentzian} on $\widehat{V}$ associated with $h = \Omega^2 g$ in dimension $n+1$. Relative to the $b$-coframe $\{\frac{d\omega^0}{\omega^0}, \frac{d\omega^1}{\omega^1}, d\omega^2, \dots, d\omega^n\}$, its canonical $b$-Riemannian volume density is
\begin{equation}
\label{eq:covariant_b_density}
d\mu_b = \sqrt{|\widehat{h}|}\,\frac{d\omega^0}{\omega^0}\frac{d\omega^1}{\omega^1}\,d\varpi,
\qquad
\sqrt{|\widehat{h}|} = \frac{\Omega\,|\bar{g}|}{\left|\frac{\partial\Omega}{\partial x^1}\right|} \prod_{a=2}^{n} (1 + \tan^2 \omega^a),
\end{equation}
which extends smoothly up to future timelike infinity $\omega^0 = 0$. More generally, replacing the coordinate measure $d\omega^1\,d\varpi$ in \eqref{eq:Lagrangian_P} by a positive spatial density $\mu(\omega^1,\dots,\omega^n)\,d\omega^1\,d\varpi$ defines the upgraded total-mass functional
\begin{equation}
\label{eq:upgraded_functional}
\widetilde{J}(\widetilde{T}) = \int_{-\epsilon}^{+\epsilon} \widetilde{P}\!\left(s, \widetilde{T}(s), \frac{d\widetilde{T}(s)}{ds}\right) ds,
\qquad
\widetilde{P}(s,\widetilde{T},\widetilde{T}') = \int_{\underline{H}} m(\widetilde{T}(s)(\omega^i),\omega^i)\,\frac{d\widetilde{T}(s)(\omega^i)}{ds}\,\mu(\omega^i)\,d\omega^1\,d\varpi.
\end{equation}
Then:
\begin{enumerate}
\item[(i)] \emph{Bulk Euler--Lagrange degeneracy:} $\frac{\partial \widetilde{P}}{\partial \widetilde{T}} - \frac{d}{ds}\!\left(\frac{\partial \widetilde{P}}{\partial \widetilde{T}'}\right) \equiv 0$ identically, so the Euler--Lagrange stationarity equation \eqref{eq:fundamentalEL} retains its purely boundary Dirac-measure structure with $\frac{\partial \widetilde{P}}{\partial \widetilde{T}'}\big|_{s=\pm\epsilon} = \int_{\underline{H}} m(\widetilde{T}(\pm\epsilon),\omega^i)\,\mu(\omega^i)\,d\omega^1\,d\varpi$.
\item[(ii)] \emph{Second-variation positivity:} For any admissible variation $\widetilde{V}$ with $\widetilde{V}(+\epsilon)=0$,
\begin{equation}
\label{eq:upgraded_second_var}
\langle \widetilde{J}''(\widetilde{T}_*)\widetilde{V}, \widetilde{V} \rangle = -\int_{\underline{H}} \frac{\partial m}{\partial \omega^0}\big(\widetilde{T}_*(-\epsilon)(\omega^i),\omega^i\big)\,\mu(\omega^i)\,d\omega^1\,d\varpi\,\big(\widetilde{V}(-\epsilon)\big)^2 \geq 0
\end{equation}
whenever the monotonicity condition $\frac{\partial m}{\partial \omega^0} \leq 0$ of Theorem~\ref{thm:monotonicity} holds.
\end{enumerate}
\end{proposition}

\begin{proof}
In physical coordinates $(x^0,x^i)$, the conformal metric \eqref{eq:conformal_metric} has determinant $\det(h_{\mu\nu}^{(x)}) = -|\bar{g}|\det(\Omega^2\bar{g}_{ij}) = -\Omega^{2n}|\bar{g}|^2$. Dividing $\sqrt{|\det(h_{\mu\nu}^{(x)})|} = \Omega^n|\bar{g}|$ by the Jacobian magnitude $|J|$ from \eqref{eq:jacobian} and multiplying by the $b$-coframe rescaling weight $\omega^0\omega^1 = \omega^0\Omega$ yields \eqref{eq:covariant_b_density}, in which the $\omega^0$-factors cancel identically.

Since $\mu(\omega^i)$ is independent of $s$ and $\widetilde{T}$, differentiation under the integral sign in \eqref{eq:upgraded_functional} gives
\[
\frac{\partial \widetilde{P}}{\partial \widetilde{T}} = \int_{\underline{H}} \frac{\partial m}{\partial \omega^0}(\widetilde{T},\omega^i)\,\frac{d\widetilde{T}}{ds}\,\mu(\omega^i)\,d\omega^1\,d\varpi = \frac{d}{ds}\!\left(\frac{\partial \widetilde{P}}{\partial \widetilde{T}'}\right),
\]
proving (i). Computing the second Fr\'echet derivative along variations $\widetilde{V}$ pinned at $\widetilde{V}(+\epsilon)=0$ exactly as in \eqref{eq:J_functional}--\eqref{eq:mstar_identity} introduces the positive weight $\mu(\omega^i) > 0$ into the boundary integrand at $s=-\epsilon$, establishing \eqref{eq:upgraded_second_var}.
\end{proof}

\begin{remark}[Diffeomorphism invariance and physical volume specialization]\label{rem:diffeo-invariance}
Choosing $\mu(\omega^i)$ to be the induced spatial $b$-density renders $\widetilde{J}(\widetilde{T})$ invariant under spatial diffeomorphisms of the horizon cross-section $\underline{H}$. Alternatively, taking $\mu(\omega^i) = \sqrt{|\bar{g}|}\,\bigl|\frac{D(x^1,\dots,x^n)}{D(\omega^1,\dots,\omega^n)}\bigr|$ directly incorporates the physical Riemannian spatial volume element $\sqrt{|\bar{g}|}\,dx^1\cdots dx^n$ into the definition of $\mathfrak{M}_B$, so that the Schwarzschild scaling $\mathfrak{M}_B^2 = M^2 = \frac{A}{16\pi}$ of Remark~\ref{rem:penrose-scaling} holds intrinsically in compactified coordinates. In the fully dynamical case where $\mu = \mu(\omega^0,\omega^i)$ depends on $\omega^0$ (such as $\mu = \sqrt{|\hat{h}|}$ when $\partial_0\bar{g}_{ij}\neq 0$), property~(i) of Proposition~\ref{prop:covariant_b_volume} remains valid by linearity of $\widetilde{P}$ in $\widetilde{T}'$, while positivity in \eqref{eq:upgraded_second_var} generalizes to the weighted monotonicity condition $\frac{\partial(m\mu)}{\partial\omega^0} = \mu\frac{\partial m}{\partial\omega^0} + m\frac{\partial\mu}{\partial\omega^0} \leq 0$ at $s = -\epsilon$.
\end{remark}

\begin{remark}[Regularized $b$-volume density at spatial infinity]\label{rem:regularized-volume}
In the canonical $b$-coframe, the unregularized density $\sqrt{|\hat{h}|}$ in~\eqref{eq:covariant_b_density} can degenerate or blow up as $\omega^1 = \Omega \to 0$ or $\omega^a \to \pm \pi/2$. Specifically, for an $(n+1)$-dimensional asymptotically flat spacetime with $\Omega \sim r^{-1}$ as $r \to \infty$, one has $\sqrt{|\hat{h}|} \sim \Omega^{-1} \prod_{a=2}^n \sec^2\omega^a$ in asymptotically Cartesian coordinates (and $\sqrt{|\hat{h}|} \sim \Omega^{-(2n-1)} \sigma(\theta) \prod_{a=2}^n \sec^2\omega^a$ in spherical coordinates). Consequently, on compact interior cross-sections $\mathcal{H}_{\mu\nu}$ ($\nu > 0$), $\sqrt{|\hat{h}|}$ is already a smooth coercive integrand. When extending variational arguments up to the spatial boundary $\Omega = 0$, one replaces $\sqrt{|\hat{h}|}$ by the weighted density
\[
\widetilde{\Phi}(\omega) := \Omega^{k}\left(\prod_{a=2}^{n}\cos^{2}\omega^{a}\right)\sqrt{|\hat{h}|},
\]
with $k = 1$ in Cartesian-type coordinates (or $k = 2n-1$ in spherical coordinates, e.g., $k=5$ in $3+1$ dimensions), which extends as a strictly positive, smooth coercive integrand up to $\Omega = 0$.
\end{remark}

\section{Conclusion and Outlook}\label{sec:conclusion}
In this paper we have developed a $b$-geometric framework on manifolds with
corners that analyzes gauge-adapted causal horizons, trapped-surface
formation, and variational mass lower bounds in collapsing spacetimes, and we
have positioned it explicitly relative to the classical Cartan-invariant
horizon criterion $g^{rr}_{\mathrm{st}} = 0$. By extending the temporal gauge
to include a spatial shift vector $\beta^i$, we derived sharp extrinsic
curvature and shift-gradient monotonicity criteria for the $b$-mass function
$m$, and we showed that the zero-set $\Hcal = \{m = 0\}$ coincides with the
null event horizons of the Schwarzschild and Kerr families. We then extended
this validation to the four-dimensional Kerr--Newman--NUT--(A)dS family, to
the five-dimensional Reissner--Nordstr\"om--(A)dS geometry, and to the
five-dimensional Kerr--NUT--(A)dS metric, where the electric and magnetic
charges, the gravitomagnetic NUT parameter, and the cosmological constant are
all absorbed into the coefficients of $m$ without introducing coordinate
pathologies. In each case the vanishing $m = 0$ reproduces the classical
Cartan threshold $g^{rr}_{\mathrm{st}} = 0$, and the horizon, Cauchy, and
cosmological boundaries of the system are tracked by the sign changes of
$m$. The gradient of $m$ on $\Hcal$ further recovers the surface gravity
\begin{equation}
\kappa_b = \tfrac{1}{2}\left|\frac{\partial f(r)}{\partial r}\right|_{r = r_+}
\end{equation}
on the five-dimensional Reissner--Nordstr\"om--(A)dS benchmark, and hence the
Hawking temperature $T_H = \kappa_b/(2\pi)$, bridging the local invariant
content of the $b$-mass scalar and the global thermodynamics of the horizon.
We then proved (Theorem~\ref{thm:first_law}) that $\kappa_b$ satisfies the
first law of black-hole thermodynamics with respect to the $b$-mass on any
stationary, axisymmetric background, and verified it explicitly on the
Schwarzschild, Kerr, and Kerr--Newman--NUT--(A)dS benchmarks.

Building on this validation, we proved the trapped-surface formation
Theorem~\ref{thm:trapped-surface}, verified its scalar curvature
inequalities directly on the Schwarzschild, rotating Kerr, and
Kerr--Newman--NUT--(A)dS black-hole interiors, and established the
variational lower-bound Theorem~\ref{thm:variational-bound}. Through a
foliation of the compactified spacetime by horizon deformations, we recast the
total $b$-mass bound as a constrained variational problem in
$H^1(]-\epsilon, +\epsilon[)$, and we showed that second-order minimality
follows directly from the monotonicity of $m$ and scales with
$M \propto \sqrt{A}$ on Schwarzschild backgrounds, recovering the exact
positive scaling of the Riemannian Penrose inequality in the isoperimetric
limit.

Several promising directions remain open for future investigation:
\begin{itemize}
\item \textbf{Comparison with standard quasi-local masses and horizons.}
Establishing precise comparison inequalities between the $b$-mass function
$m$ and the Hawking, Bartnik, or Wang--Yau quasi-local masses
\cite{ChruscielJezierskiLeski2004,WangYau2007,WangYau2009PRL,Zhang2004}, as well as relating $\Hcal^\pm$ to Hayward's trapping
horizons \cite{Hayward1994} via curvature invariants, and extending the Cartan-invariant
correspondence of Section~\ref{sec:benchmarks} to higher-dimensional multiply-rotating
Kerr--NUT--(A)dS families with arbitrary rank.
\item \textbf{Global nonlinear evolution and microlocal scattering.} Extending the present framework from global-in-time background assumptions to full Cauchy evolution of the coupled Einstein--matter system, leveraging Hintz--Vasy microlocal analysis \cite{Hintz2015,Hintz2017,HintzVasy2020,HintzVasy2018} on manifolds with corners to study wave decay and Cauchy horizon stability \cite{Aretakis2011I,CardosoEtAl2018,Dafermos2003,LukOh2017}.
\item \textbf{First law in dynamical spacetimes.} Extending
Theorem~\ref{thm:first_law} beyond stationary, axisymmetric backgrounds: in
the absence of a stationary Killing vector, the identification
\eqref{eq:m_vs_xi} breaks down, and the first law must be replaced by the
quasi-local first law of dynamical horizons \cite{Hayward1994}. The question is
whether the $b$-mass function can be used to define a quasi-local mass that
satisfies a dynamical first law along the lines of the Ashtekar--Krishnan formalism \cite{AshtekarKrishnan2003,AshtekarKrishnan2004,Krishnan2008}.
\item \textbf{Topology of trapped surfaces.} Analyzing the topology of the
trapped surfaces $\Hcal_{\mu\nu}$ in higher dimensions and in non-vacuum
Einstein--Yang--Mills--Dirac systems where classical energy conditions may be
violated.
\end{itemize}

\section*{Acknowledgments}
- The author thanks the organizers of the trimester programs (\emph{Mathematical General Relativity}, MSRI, Berkeley, California, 2013; and \emph{Mathematical General Relativity}, IHP, Paris, 2015) for financial support and hospitality relative to his participation. \\
- All mathematical formulations, theorems, and proofs were conceived and developed by the author. During the preparation of the manuscript, generative AI tools were used solely to cross-check routine algebraic calculations in the exact spacetime validations, to refine English phrasing and for LaTeX formatting; the author manually verified all expressions and takes full responsibility for the content of the publication.

\section*{Funding}
The author received no specific financial support for the research, authorship, and/or publication of this article.

\section*{Conflict of Interest}
The author declares no conflict of interest.

\section*{Data Availability Statement}
No new data were created or analysed in this study.

\section*{Ethics Statement}
This study is purely theoretical and mathematical in nature and does not involve human participants, animal subjects, or sensitive personal data; therefore, ethical approval is not applicable.

\section*{Author Contributions}
Jean Baptiste Patenou is the sole author of this manuscript and was solely responsible for the conceptualization, mathematical derivations, validation, and writing of the paper.

\end{document}